\documentclass[fleqn,usenatbib]{mnras}

\usepackage{newtxtext,newtxmath}

\usepackage[T1]{fontenc}
\usepackage{xcolor}

\DeclareRobustCommand{\VAN}[3]{#2}
\let\VANthebibliography\thebibliography
\def\thebibliography{\DeclareRobustCommand{\VAN}[3]{##3}\VANthebibliography}

\usepackage{graphicx}	
\usepackage{amsmath}	
\usepackage{tablefootnote}
\usepackage{textgreek}

\newcommand{\brg}{Br$\gamma$}
\newcommand{\um}{$\mu$m}
\newcommand{\NaI}{Na~{\sc i}}

\title[The inner disc of M8 EIR]{The inner gaseous disc of the massive young stellar object M8E\,IR: spatially resolved Br$\gamma$, Na\,{\sc i}, and CO emission with VLTI}

\author[M. Koutoulaki et al.]{
Maria Koutoulaki$^{1}$\thanks{E-mail: m.k.koutoulaki@leeds.ac.uk},
E. Koumpia$^{2}$,
Ren\'e D. Oudmaijer$^{3,1}$,
Alessio Caratti o Garatti$^{4}$,
Y.I.~Bouarour$^{5}$,
\newauthor
W.-J.~de Wit$^{6}$,
R. Garcia Lopez$^{7}$,
and S.L. Lumsden$^{1}$
\\
$^{1}$School of Physics \& Astronomy, University of Leeds, Woodhouse Lane, LS2 9JT, Leeds, UK\\
$^{2}$Joint ALMA Observatory, Alonso de C\'ordova 3107, Vitacura, Santiago, Chile\\
$^{3}$Royal Observatory of Belgium, Ringlaan 3, 1180 Brussels, Belgium\\
$^{4}$INAF -- Osservatorio Astronomico di Capodimonte, Salita Moiariello 16, 80131 Napoli, Italy\\
$^{5}$Universit\'e Grenoble Alpes, CNRS, IPAG, 38000 Grenoble, France\\
$^{6}$ESO, Alonso de C\'ordova 3107, Vitacura, Casilla 19001, Santiago, Chile\\
$^{7}$University College Dublin (UCD), Belfield, Dublin, Ireland
}

\date{Accepted XXX. Received YYY; in original form ZZZ}

\pubyear{\the\year{}}

\begin{document}
\label{firstpage}
\pagerange{\pageref{firstpage}--\pageref{lastpage}}
\maketitle

\begin{abstract}
{
Studying the inner discs of massive young stellar objects (MYSOs) is essential for understanding the accretion and ejection processes that govern their formation.
We aim to spatially resolve the inner gaseous disc of the massive protostar M8E\,IR.
We combine VLTI/GRAVITY high spectral resolution ($R\sim4000$) observations with VLTI/PIONIER H-band interferometry and spectra from the Immersion Grating Infrared Spectrometer (IGRINS; $R\sim45,000$). The interferometric observables are characterised with Bayesian geometric models and modelled with PMOIRED, while the CO bandhead emission is analysed with an LTE disc model.
The H-band continuum is best reproduced by an extended disc (8.2 mas; 10.9 au) with an unresolved companion at 2.41 mas (3.20 au), the closest resolved MYSO binary to date. The K-band continuum is described by an inclined ring consistent with the expected dust sublimation radius. All line tracers originate inside the dusty sublimation rim, with characteristic sizes of 3.18 au for Br$\gamma$, 3.79 au for Na\,{\sc i}, and 1.70 au for CO. The CO bandhead spectrum indicates warm ($T = 3000$ K), dense gas between 1 and 3 au.
These results provide the first spatially resolved comparison of the Br$\gamma$, Na\,{\sc i}, and CO emitting regions relative to the dusty continuum in M8E\,IR. Besides constraining the innermost disc of a massive protostar, the companion detection points to a possible dearth of very close companions in this early phase. This would indicate that strong secular evolution, leading to higher close-binary fractions on the Main Sequence, plays an important role in the formation of massive binaries.
}
\end{abstract}




\section{Introduction}

Massive stars impact a vast range of scales and processes, from re-ionisation of the
Universe, to the physical and chemical evolution of galaxies, to the regulation of the interstellar medium, to the formation of star clusters and even the formation of planets around stars in such clusters.

In recent years, significant progress has been made in understanding the formation of high-mass young stellar objects (MYSOs; i.e. $M_*$ $\geq$ 8 $M_{\odot}$, $L_{bol}$ $\geq$ 5$\times$ 10$^3$ $L_{\odot}$). The latest observational and theoretical studies present evidence that MYSOs are born in the same way as their low-mass counterparts, via disc accretion, rather than through coalescence of lower mass stars (\citealt{Rosen2019,Klassen2016,Kraus2010}). While massive protostellar discs have been established, little is known about how they eventually disperse \citep{Koumpia2021}, and the role played by the central protostar. 
A recent interferometric study at mid-infrared wavelengths (VLTI/MIDI) has shown substructures in the discs of 8 MYSOs and in particular, one source (NGC 2264 IRS1) showed a spiral-gap structure (\citealt{Frost2021}). These substructures could result from a forming companion; thus, understanding their formation is vital since massive stars have a high binary fraction (e.g. 72\%, \citealt{Chini2012}). Binary studies of statistically meaningful samples of MYSOs have been sparse, however. Thus far, the largest such study, on near-infrared imaging surveys of hundreds of objects probing separations from 1000 to 100,000 au, returned a multiplicity fraction of order 50\% (\citealt{Shenton2024}, see also \citealt{Pomohaci2019} and \citealt{Bordier2024} who returned similar fractions but for smaller samples). Optical and near-infrared interferometric data on smaller, less than 100 au, separation binaries have been restricted to small samples or individual studies (e.g. \citealt{Kraus2017,ZhangTan2019,Koumpia2021}), with \citet{Koumpia2019} reporting on the closest resolved massive young binaries to date at separations of 30-50 au. 

Investigating their disc inner structure, where the mass transfer to the protostar occurs, gives us insights into determining the physical and dynamical characteristics and the accretion/ejection processes in MYSOs (\citealt{Scoville1983, Simon1984,Bunn1995, Porter1998}). For typical distances of a few kpc, high angular resolution (i.e. a few milli-arcseconds, mas) is required to spatially resolve these discs down to au scales.

Near-infrared interferometry is therefore the only available tool able to directly reveal the accretion and ejection processes, traced by warm/hot atomic (Br$\gamma$) and molecular (CO) shocked emission, and the inner dusty disc traced by the near-infrared (NIR) continuum at temperatures from several hundreds to a few thousands of Kelvin. The Br$\gamma$ emission line is often visible in the {\it K}-band spectra of young stars and originates in hot gas ($T$ $\sim$ 10000 K) from accretion onto the protostar, from the inner gaseous disc, or from more spatially extended disc winds/jet \citep{Kraus2010,Weigelt2011,Cooper2013,Caratti2015,Pomohaci2017}. It was not until recently that \citet{Koumpia2021} conducted the first mini-survey of MYSOs in the {\it K-}band (using ESO/VLTI GRAVITY, AMBER) probing the inner disc by spatially resolving the dust continuum emission and the ionised gas (Br$\gamma$). They showed that the Br$\gamma$ emitting region is similar to or smaller than the region where the hot dust resides. This hampers a straightforward interpretation of the origin of the emission because compact Br$\gamma$ emission can originate from the inner disc, a jet or a disc wind; thus, a more direct tracer of the inner disc is the CO overtone emission that traces dense gas at temperatures of 2000-5000 K \citep{Ilee2013,Koutoulaki2021,Koumpia2024}.

This paper presents a near-IR interferometric study of the young star M 8E IR (RAFGL 2059, hereafter M8EIR) using the ESO VLTI instruments PIONIER and GRAVITY, along with the high spectral resolution spectrograph IGRINS on Gemini. M8EIR is a massive young star of about 13.5 $M_{\odot}$ and a luminosity of $\sim$ 12000 $L_{\odot}$ \citep{Ilee2013}, located at a distance of 1.33 kpc. \citet{Frost2021} performed a multi-wavelength study at mid-infrared wavelengths (interferometry and imaging) and, with the help of radiative transfer modelling, they found the presence of a $5\times10^5$ au envelope. Moreover, a disc with a maximum radius of 2000 au was found, and outflow cavities were also present \citep[see also][]{Mitchell1992}. An inner hole with a radius of around 30 au was needed to improve their fit.

The structure of the paper is as follows: Section 2 presents the observations and data reduction, and Sections 3, 4, and 5 present the results, discussion, and conclusions, respectively.

\section{Observations and data reduction}

\subsection{IGRINS near-infrared spectroscopy}

Near-infrared {\it H-} and  {\it K-}band spectra were obtained using the visiting instrument IGRINS (Immersion GRating INfrared Spectrometer) on the 8m Gemini-South telescope  \citep{Park_IGRINS2014,Lee_IGRINS2016,Mace_IGRINS2018}. The slit size was 1''$\times$15'', and the plate scale was 0.27'' pixel$^{-1}$. The spectra cover the entire wavelength range from 1.5-2.45 $\mu$m with a resolving power of R=45,000, corresponding to a velocity resolution of 7 km s$^{-1}$ at 2 $\mu$m. The observations were conducted on the 14th of February 2024 (UT) under the program ID GS-2024A-Q-208. The weather conditions were clear, with a relative humidity of 34.3\% and an airmass ranging from 1.575 to 1.569 during the observations. The spatial FWHM measured from the rectified 2D spectrum corresponds to an average seeing of approximately 1.1''. M8EIR was observed in eight exposures of 20 s duration using an ABBA nodding sequence along the slit.
The  ABBA sequence was selected for the observations to subtract the sky background. A standard star of spectral type A0 (HIP 79332) was observed at the same airmass as the source to facilitate correction for telluric absorption.  The data were reduced using the standard pipeline \citep{Kaplan_2024}, and the signal-to-noise ratio (SNR) was around 300 in the continuum around Br$\gamma$. The Br$\gamma$ absorption line of the telluric standard star was removed prior to the telluric correction.  

\subsection{Interferometry}

\begin{figure}
\centering
\includegraphics[width=1.0\columnwidth]{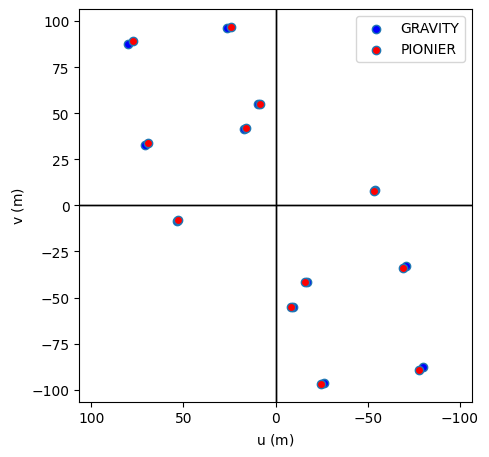}
\caption{UV-plane coverage of the PIONIER (red) and GRAVITY (blue) observations of M8EIR. Each point represents a projected baseline measurement.}
\label{fig:uv-plane}
\end{figure}
\subsubsection{\textit{PIONIER} data}

Near-infrared interferometric observations of M8EIR were also conducted in the H-band (1.66 $\mu$m) using the PIONIER instrument \citep{LeBouquin2011} on the VLTI with the UTs. These observations allowed simultaneous measurements across six baselines and three independent closure phases, and were conducted during the night of 2024 June 1-2 with programme ID 0111.D-2400(B). The spectral resolution was limited to a single spectral channel (FREE-mode), with \( \lambda / \Delta\lambda \sim 5 \) (bandwidth $\sim$0.3 $\mu$m) over the H-band. The projected baselines ranged from approximately 45 m to 120 m, corresponding to angular resolutions ranging from 3.8 mas to 1.4 mas at 1.66 $\mu$m, which translates to spatial scales from 5.0 au to 1.9 au at the distance of the source (1.33~kpc). The uv-plane is presented in Figure~\ref{fig:uv-plane}, while the resulting projected baseline lengths and position angles (PAs
) are shown in Table\,\ref{tab:obs}.

The atmospheric seeing during the night of observations varied between $0.314\arcsec$ and $0.927\arcsec$, with coherence times ranging from 4.5 ms to 5 ms. HD164602 (H magnitude 6.57, limb-darkened diameter 0.269 mas) was used as standard calibrator, and is located within $30\arcmin$ from the science target.

The data reduction was performed using the PIONIER automated pipeline (PNDRS2; \citealt{LeBouquin2011}). The interferometric observables are comprised of the squared visibilities (V$^{2}$) and the closure phases (CP).

\subsubsection{\textit{GRAVITY} data}
M8EIR was observed using the VLTI with the {\it K-}band beam combiner \textit{GRAVITY}  \citep{GRAVITY2017} on 21 April 2019 with programme ID 0103.C-0347(E). The observations were performed using the 8\,m unit telescopes. The resulting projected baselines and position angles (PAs) are shown in Table\,\ref{tab:obs}.

The observations were performed in single-field high-combined mode of GRAVITY, in which the visibilities of the science target are recorded on both the fringe-tracker detector (at low spectral resolution, $\mathcal{R}=30$) and the science detector (at the high spectral resolution, $\mathcal{R}=4000$). The detector integration time (DIT) on the fringe tracker and science detector was set to 0.85\,ms and 30\,ms, respectively, with a total exposure time of 5\,min per block on the science detector. This resulted in a total integration time on source of 1\,hr. The uv-plane of the observations can be seen in Fig. \ref{fig:uv-plane}.

The data were reduced using the instrument pipeline (version 1.6.0). The calibrator star HD\,183442 (B3 II/III) was used to calibrate the transfer function. The wavelength calibration was refined using the atmospheric telluric absorption lines in the spectra of both the target and calibrator. In addition, the spectrum of the calibrator was used to correct the target spectrum for the absorption telluric features and the instrumental response.

For the continuum analysis, the fringe-tracker data were used, as the fringe tracker operates at higher frequencies, making it less sensitive to atmospheric changes. There is no significant difference between the level of the calibrated visibilities measured by the fringe tracker and the science detector.

\begin{table*}
\caption{Log of the VLTI/\textit{GRAVITY} and VLTI\textit{PIONIER} observations}             
\label{tab:obs}      
\centering     
\scalebox{0.94}{
\begin{tabular}{c c c c c c c c c c}     
\hline\hline       
Object & Observation& 
 UT$\rm^{a}$ &Baseline& PA& Spectral&Wavelength &  UD\\ 
Name & Date &
Array &Range&& Mode$\rm^{b}$&  & Diameter$\rm^{c}$\\
&&&(m)&(\rm$^{o}$)&&($\mu$m)&(mas) \\
\hline                    
  M8&2019 April. 21&UT1-UT2-UT3-UT4&54/78/119/45/100/56&99/65/42/22/15/10&HR-K&1.99-2.47& \\
  HD\,183442&2019 April. 21&UT1-UT2-UT3-UT4&54/78/119/45/100/56&99/65/42/22/15/10&HR-K&1.99-2.47&0.064 \\
  M8&2024 June. 1-2&UT1-UT2-UT3-UT4&53/77/118/45/100/56&98/64/40/20/13/8&FREE-H&1.66& \\
  HD164602&2024 June. 1-2&UT1-UT2-UT3-UT4&53/77/118/45/100/56&98/64/40/20/13/8&FREE-H&1.66& 0.269\\

\hline 
\end{tabular}}
\medskip
\parbox{\linewidth}{\footnotesize
$^{a}$ Unit Telescope,
$^{b}$ High spectral resolution in {\it K}-band,
$^{c}$ Uniform-disc diameter derived from the software package SearchCal from Jean-Marie Mariotti Center (JMMC).
}
\end{table*}

\section{Results}

\begin{figure*}
    \centering
    \includegraphics[width=0.3\textwidth]{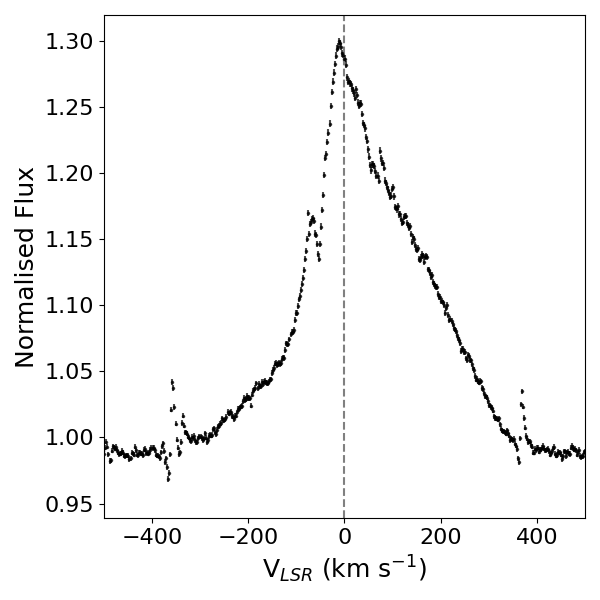}
    \includegraphics[width=0.3\textwidth]{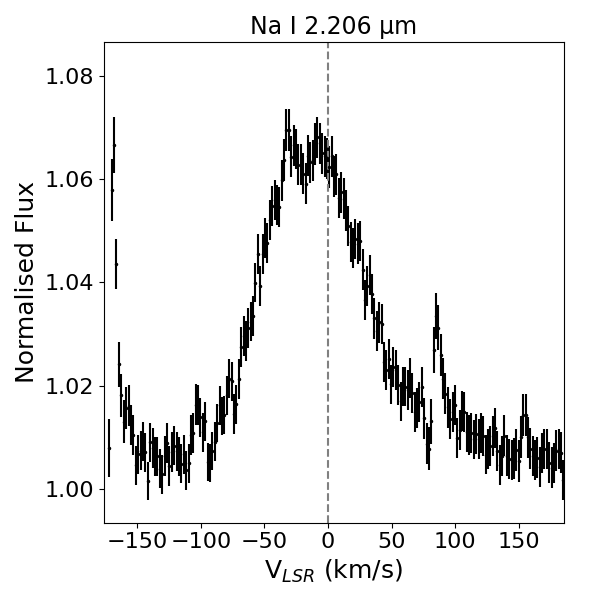}
    \includegraphics[width=0.3\textwidth]{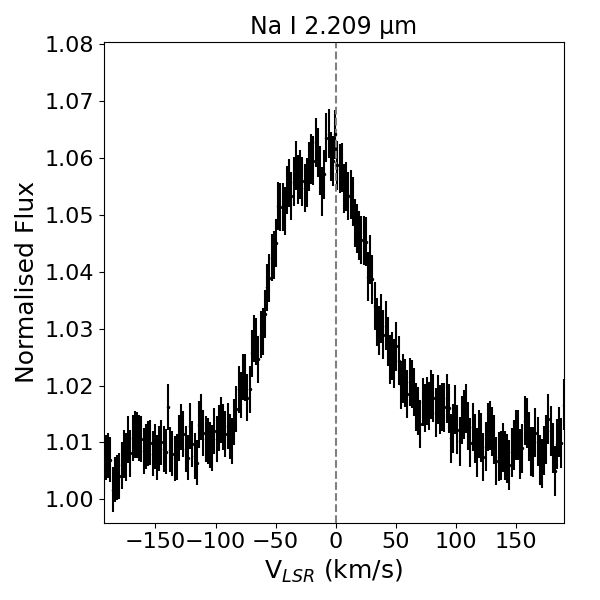}
    \caption{IGRINS continuum-normalised spectrum of the Br$\gamma$ emission line and the \NaI\ doublet plotted as a function of velocity corrected for LSR.}
    \label{fig:IGRINS_Brg+NaI_vlsr}                         
\end{figure*}


\subsection{The spectrum}

Fig.~\ref{fig:IGRINS_Brg+NaI_vlsr}  zoom in on the strongest atomic emission lines in the {\it K-}band. 
These are the 2.16 $\mu$m hydrogen recombination Br$\gamma$ line, the \NaI\ doublet in emission at 2.206 and 2.209 \um.

Br$\gamma$ had been observed before; the line appears asymmetric with a significantly weaker blue emission wing which was also reported by \citet{Bunn1995}. This was interpreted by those authors as blueshifted absorption against the stellar continuum. We measure an Equivalent Width (EW) of  $-7\,\textup{\AA}$, which is consistent with the value measured by \citet{Porter1998}, and slightly larger than the \citet{Bunn1995} measurements, who in turn report a much stronger line to earlier values like those of \citet{Simon1984}, suggesting some variability in the line. \citet{Simon1984} and \citet{Bunn1995} measure similar FWHM of the line with 120 and 110 kms$^{-1}$ respectively.

Although {\it K-}band spectra of the object have been published earlier, this is the first time a clear detection of the Na{ \sc i} doublet is made.  \citet{Porter1998}  did cover the line but at lower resolution only, and flagged that there might be emission present. The EW of the components are $-0.5\,\textup{\AA}$ and $-0.4\,\textup{\AA}$, and the FWHM values are $7.7\,\textup{\AA}$ and $7.0\,\textup{\AA}$.

As will be shown later, the CO bandheads are in emission,  the first bandhead (v=2-0) has the highest intensity, while the others have a lower peak value (v=3-1, v=4-2). The profiles on the blue part of the bandhead are pretty sharp, indicating a low Keplerian velocity and thus low inclination as also indicated by \citet{Ilee2013} and \citet{Wheelwright2010} who derived an inclination of 14$^{+10}_{-14}$ and 15.8$^{+2.0}_{-2.8}$ degrees respectively from fitting the first bandhead.  


\subsection{Interferometric observables}
\label{results:intobs}

\subsubsection{PIONIER}

\begin{figure*}
\includegraphics[width=\columnwidth]{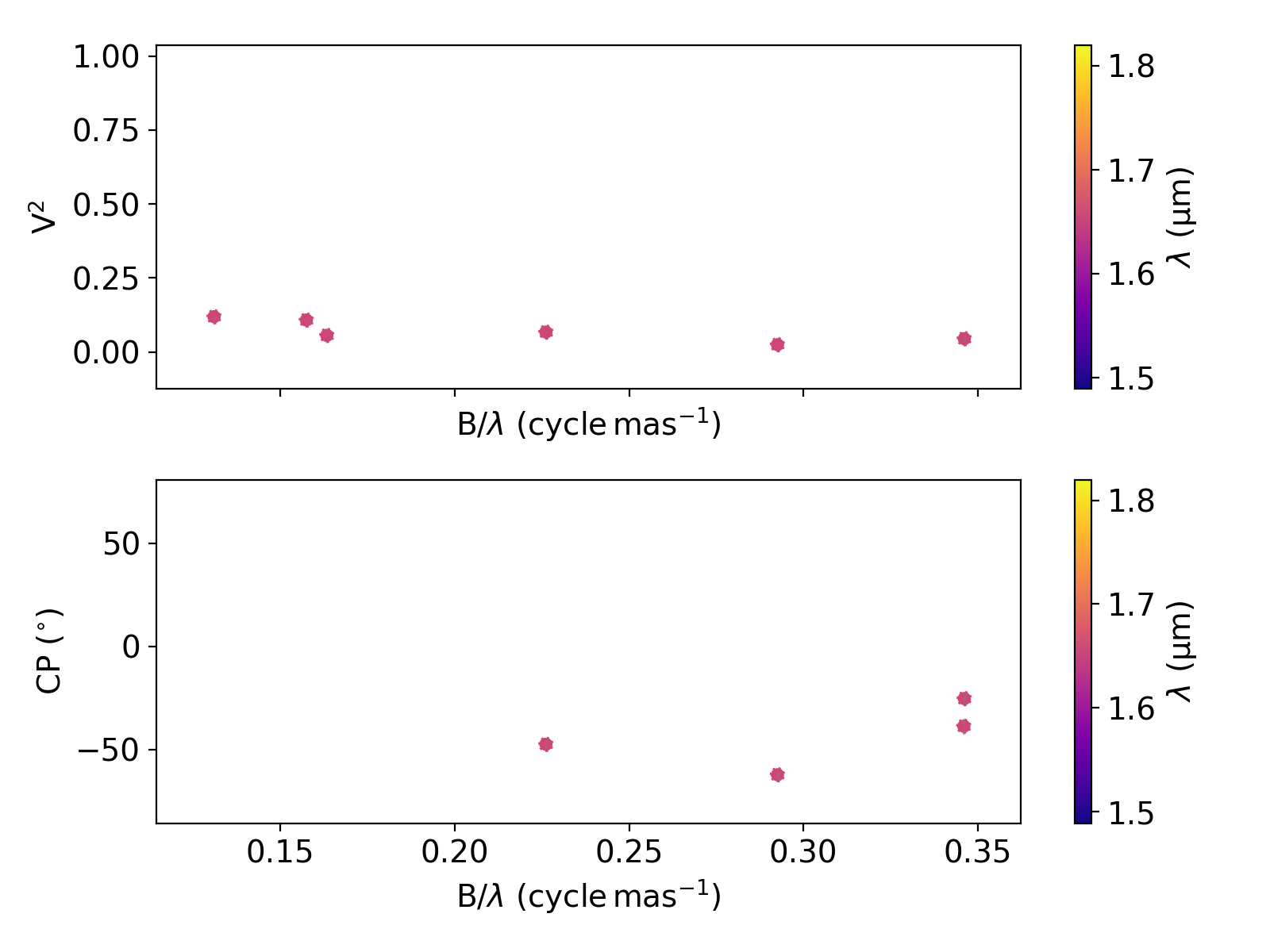}
\includegraphics[width=\columnwidth]{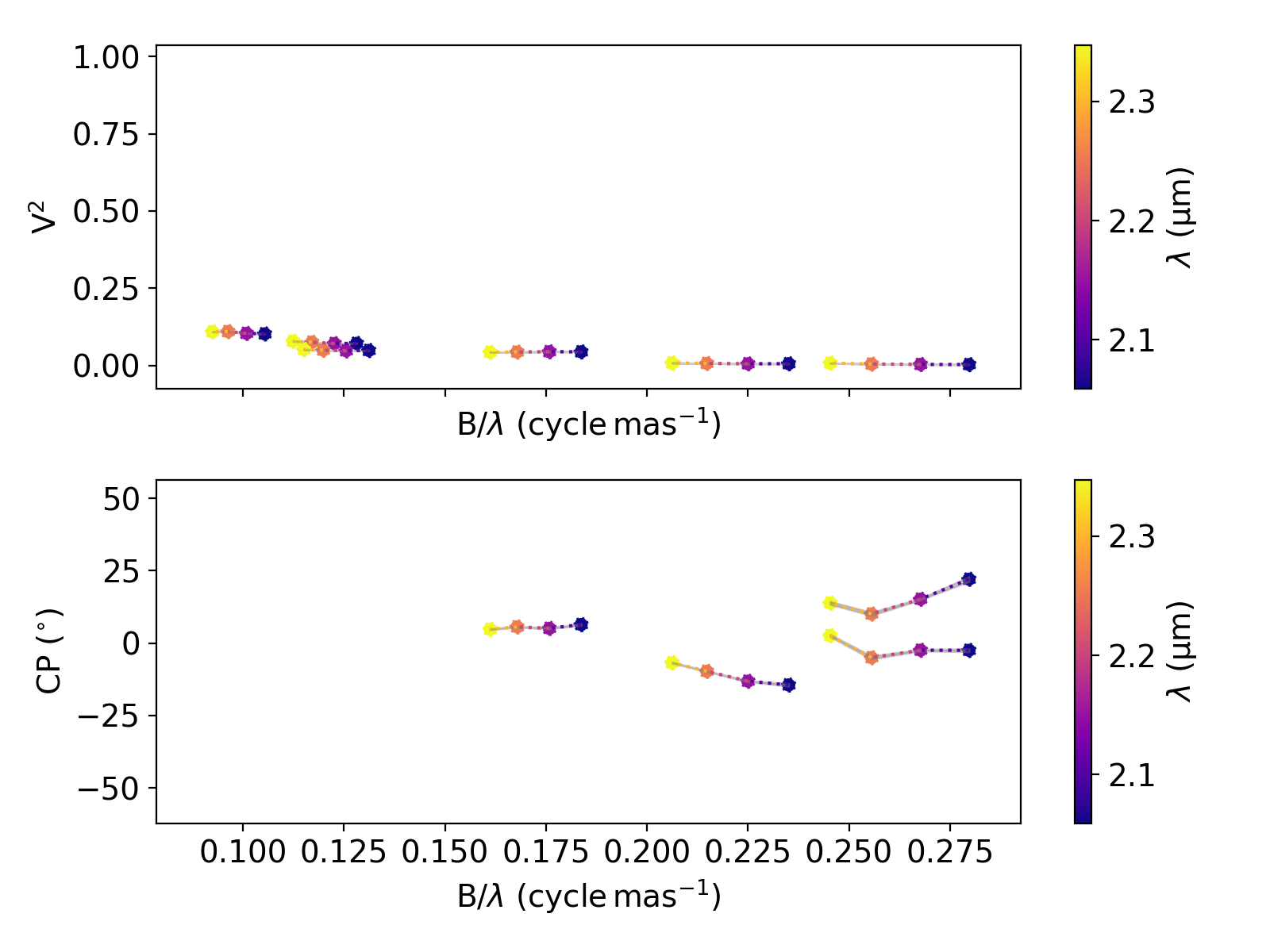}
\caption{
Squared visibilities (top) and closure phases (bottom) of M8EIR obtained with PIONIER (left) and GRAVITY (right), plotted as a function of spatial frequency.
}
\label{fig:pionier_gravity_obs}
\end{figure*}

As can be seen in Fig.~\ref{fig:pionier_gravity_obs}, the observed visibilities of the 1.6~$\mu$m continuum towards M8EIR show a generally low visibility amplitude, decreasing as the baseline increases. In particular, the visibility amplitudes are consistently below 0.2 across all baselines (40~m - 120~m), with a slight scatter. At the shorter baselines, the visibility reaches its maximum value of 0.12$\pm$0.01, suggesting that a significant fraction of the emission is already resolved out at these scales. As the baseline increases beyond 100 meters, the visibilities decline to near-zero values, which is typical of a well-resolved emission with little unresolved flux. These observed closure phases show a significant deviation from zero at all triplet combinations. The values range from approximately -20 to -60 degrees. The observed closure phases indicate that the source displays asymmetric structures in its continuum emission.

The significant closure phase signal in combination with the observed shape of the visibility curve strongly indicates a non-point source structure with substantial asymmetries, likely due to the combined effects of a disc-like (asymmetric) structure and/or a potential binary companion. 

\subsubsection{GRAVITY}

\begin{figure*}
\includegraphics[width=\textwidth]{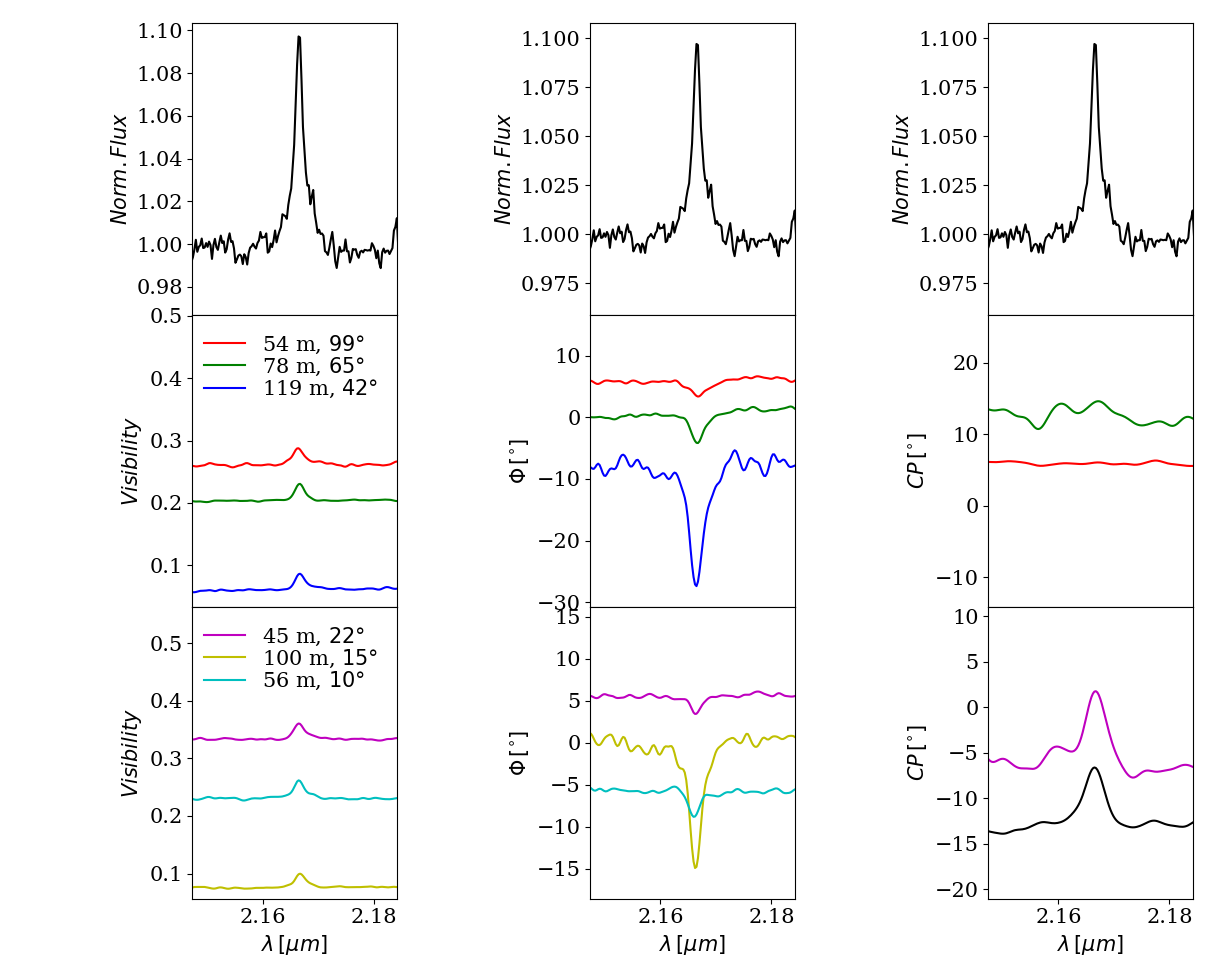}
\caption{GRAVITY interferometric observables of M8EIR across the Br$\gamma$ line. The top panels show the spectrum normalised to the continuum. The visibilities, differential phases, and closure phases are shown in the left, middle, and right panels, respectively. The differential phases have been shifted by $\pm 5\degr$ for clarity. Differential and closure phases are given in degrees.}
\label{fig:M8_Brg}
\end{figure*}

\begin{figure*}
\includegraphics[width=\textwidth]{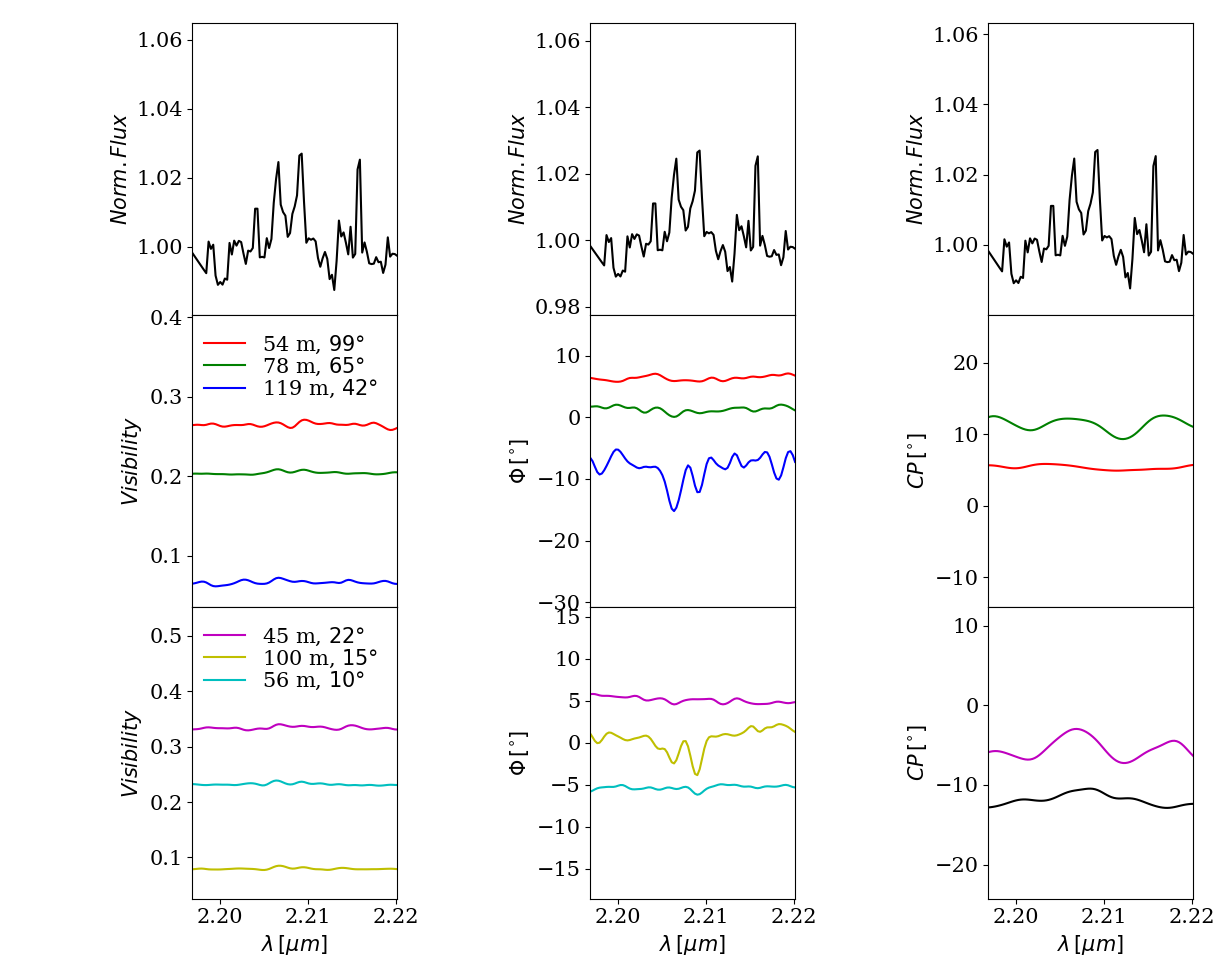}
\caption{GRAVITY interferometric observables of M8EIR across the \NaI\, line. The top panels show the spectrum normalised to the continuum. The visibilities, differential phases, and closure phases are shown in the left, middle, and right panels, respectively. The differential phases have been shifted by $\pm 5\degr$ for clarity. Differential and closure phases are given in degrees.}
\label{fig:M8_NaI}
\end{figure*}

\begin{figure*}
\includegraphics[width=\textwidth]{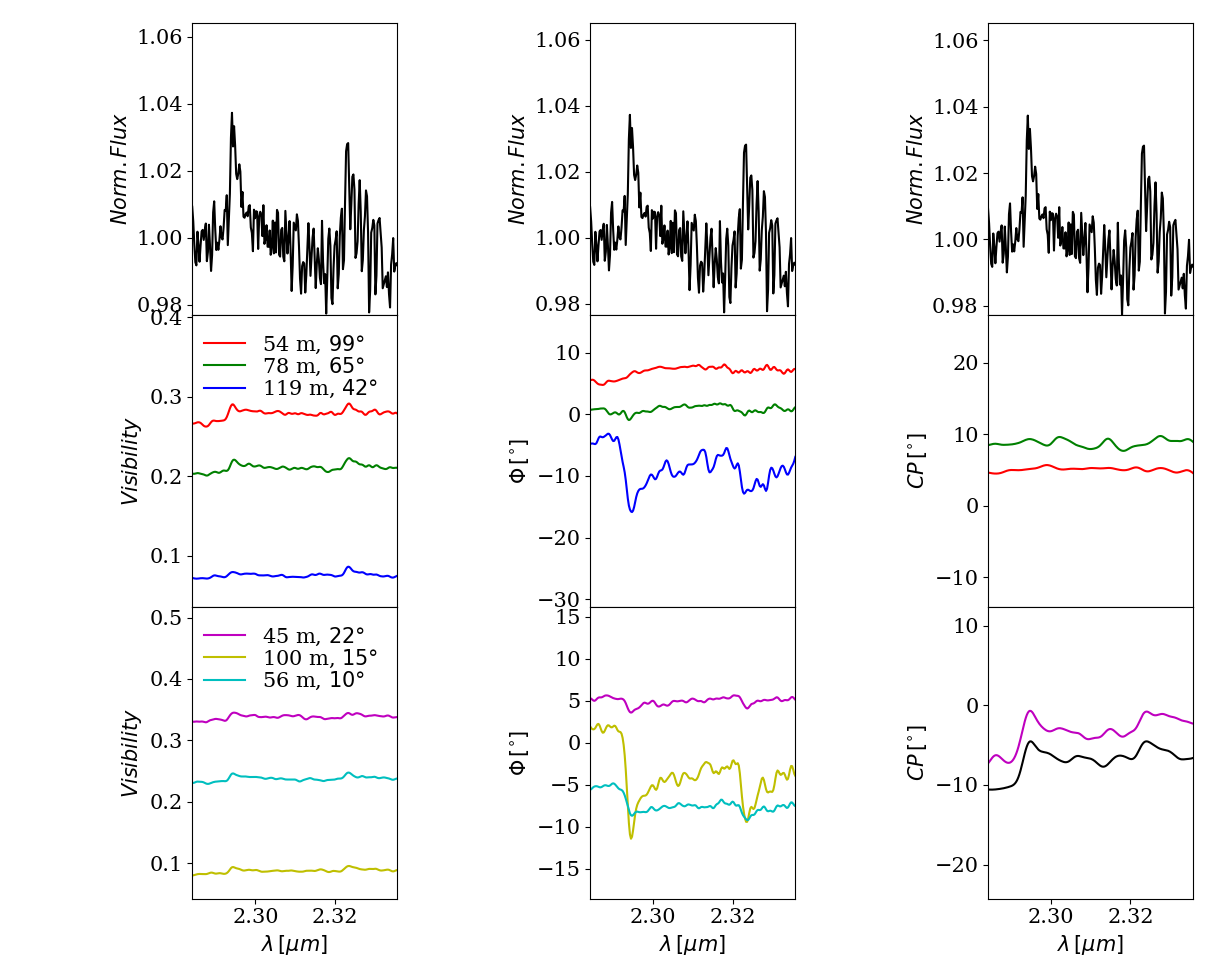}
\caption{GRAVITY interferometric observables of M8EIR across the CO lines. The top panels show the spectrum normalised to the continuum. The visibilities, differential phases, and closure phases are shown in the left, middle, and right panels, respectively. The differential phases have been shifted by $\pm 5\degr$ for clarity. Differential and closure phases are given in degrees.}
\label{fig:M8_CO}
\end{figure*}

The GRAVITY observations of M8EIR provide a spectrum, six spectrally dispersed visibility amplitudes and differential phases, and four closure phases. These observables are shown in Figs~\ref{fig:M8_Brg}–\ref{fig:M8_CO}.

The continuum is well resolved on all baselines, with visibility amplitudes ranging from approximately 0.1 to 0.3. For every baseline, the visibilities across the \brg, line, the \NaI\ doublet, and the CO bandheads increase relative to the continuum, indicating that the line-emitting regions are more compact than the continuum-emitting region. Clear differential phase signals are detected across all three spectral features on most baselines, revealing wavelength-dependent photocentre shifts of the line-emitting regions relative to the continuum.

Non-zero closure phases are detected in the continuum, indicating that the continuum brightness distribution is asymmetric. In addition, closure phase signals are detected across the \brg, line, the \NaI\ doublet, and the CO bandheads. To our knowledge, this is the first detection of both differential and closure phase signatures across the \NaI\ doublet and the CO bandhead emission in a MYSO.

The continuum-subtracted line visibilities were obtained by averaging over three consecutive spectral channels around the line peak. The resulting visibilities as a function of spatial frequency are shown in Fig.~\ref{fig:line_geomfit}.

\section{Modelling the data}

In this section, we model the CO bandhead spectrum using an LTE disc model to constrain the physical properties of the CO-emitting gas. We also model the {\it H}- and {\it K}-band interferometric observations using geometric models, with the {\it K}-band data requiring a more sophisticated geometric description than the {\it H}-band observations.

\subsection{The CO spectrum}
\label{sec:COmodel}

Following \cite{Koutoulaki2019,Koutoulaki2021}, and \cite{Kraus2000}, we computed synthetic spectra and intensity maps of the CO bandhead emission as a function of wavelength.
In brief, the CO emitting region was modelled as a disc of gas in local thermodynamic equilibrium (LTE) conditions with power laws for the temperature ($\textit{T}$), and column density ($N_{\rm CO}$),  rotating at a Keplerian velocity $v_{rot}$, around the central star. In each vibrational band, we considered 100 rotational transitions; each \textit{J} component has a Gaussian profile of width $\Delta \rm v$.
We created a spectrum over the range covered by the observed bandheads, with very high spectral resolution ($\mathcal{R}=100000$), so that each individual \textit{J} transition profile is well sampled. We first computed the total optical depth at each wavelength, then the intensity given by $I(\nu, \textit{J})=B_{\nu}(T)(1-e^{-\tau_{\nu,\textit{J}}})$. 

\begin{figure*}
    \centering
    \includegraphics[width=1.0\textwidth]{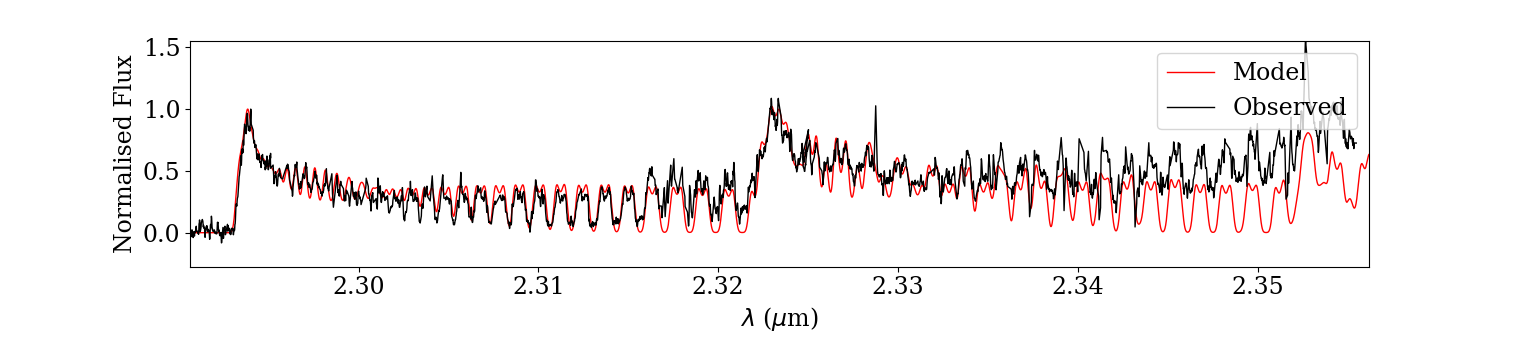}
    \caption{Continuum-subtracted CO spectrum, normalised to the peak of the first bandhead (black). The best-fitting LTE model is shown in red. The corresponding best-fitting model parameters are listed in Table~\ref{tab:CO_fit}.}
    \label{fig:IGRINS_CO}                         
\end{figure*} 
The resulting spectrum was then convolved over the Keplerian velocity pattern, reduced to the instrumental spectral resolution of $\mathcal{R}=45000$, and normalised to the peak of the first bandhead. The bandhead profiles depend on eight free parameters: the temperature ($\textit{T}$), the column density of CO ($N_{\rm CO}$), p, q, the inner radius r$_{in}$, the outer radius r$_{out}$, the intrinsic line width $\Delta \rm v$, and the inclination.
The best-fitting parameters were determined through visual inspection of the agreement between the model and the observed data. Parameter uncertainties were estimated by varying each parameter individually and visually assessing the resulting deviations from the best-fitting solution. The results of the fit can be seen in the Table. \ref{tab:IGRINS_fit} and shown in Fig.~\ref{fig:IGRINS_CO}. We find that the CO emission arises from relatively warm ($T \approx 3000$ K) and dense gas ($N_{\rm CO} \approx 4.4\times10^{20},\rm cm^{-2}$), and with a radius from 1 to 3 au.

\begin{table*}
\caption{LTE disc fit of the IGRINS CO bandhead spectrum}             
\label{tab:IGRINS_fit}      
\centering     
\scalebox{1}{
\begin{tabular}{c c c c c c c c}     
\hline\hline       
T (K) & N$_{\mathrm{CO}}$ ($\mathrm{cm}^{-2}$)& i ($^{\circ}$) &$\Delta$v (km s$^{-1}$) & r$_{\mathrm{in}}$ (au) & r$_{\mathrm{out}}$ (au) & p & q \\ 
\hline                    
  $3000^{+800}_{-200}$&$4.4^{+2.6}_{-0.001}\times10^{20}$&$20^{+5}_{-2}$&$30^{+5.0}_{-10}$&$ 1^{+0.8}_{-0.2}$&$3^{+0.3}_{-1.0}$&$-0.5^{+0.2}_{-0.3}$ & $-1^{+0.8}_{-3.5}$ \\
\hline 
\end{tabular}
}
\label{tab:CO_fit}
\end{table*}

\subsection{Initial Interferometric modelling}

To obtain an initial characterisation of the circumstellar environment and reduce the parameter space explored by PMOIRED, we performed a preliminary geometric modelling of the interferometric observables using a custom-developed Python tool. The code combines non-linear least-squares optimisation with Bayesian parameter estimation through Markov Chain Monte Carlo (MCMC) sampling using the \texttt{emcee} package \citep{emcee2013}. This approach provides estimates of the characteristic size, inclination, position angle, and multiplicity of the emitting regions, together with their associated uncertainties, which were subsequently adopted as initial guesses for the PMOIRED analysis.

This tool was applied to the PIONIER H-band continuum and to the GRAVITY K-band continuum datasets, while continuum-subtracted line visibilities derived from the Br$\gamma$, Na\,{\sc i}, and CO emission lines were modelled independently.

For the continuum emission, several geometrical brightness distributions were considered, including an inclined Gaussian, an inclined ring, an unresolved binary, and combinations of an extended component with an unresolved companion (Gaussian+binary or Ring+binary). The corresponding complex visibilities were computed from the Fourier transform of the adopted intensity distributions \citep[e.g.][]{Berger2007}.

For spectral lines, the continuum contribution was removed before fitting the line-emitting component. The continuum subtracted visibility was derived from the observed total visibility, continuum visibility, line-to-continuum flux ratio, and differential phase according to

\begin{equation}
V_{\rm line}=
\frac{
\sqrt{
(F_tV_t)^2+
(F_cV_c)^2-
2F_tV_tF_cV_c\cos\phi
}
}{F_l},
\label{eq:vline}
\end{equation}

where $F_t$ and $V_t$ are the total flux and visibility measured within the spectral channel, $F_c$ and $V_c$ are the continuum flux and visibility estimated from neighbouring continuum channels, $F_l=F_t-F_c$ is the pure line flux, and $\phi$ is the measured differential phase within the line \citep{Weigelt2007}. Uncertainties on the continuum-corrected line visibilities were propagated analytically from the errors on the measured visibilities, continuum visibilities, and differential phases.

The complex visibility of an unresolved binary system was modelled as

\begin{equation}
V(u,v)=
\frac{
1+
r\exp
\left[
-2\pi i
\left(
u\Delta\alpha+
v\Delta\delta
\right)
\right]
}
{1+r},
\end{equation}

where $r$ is the flux ratio between the companion and the primary component, and $(\Delta\alpha,\Delta\delta)$ denote the relative astrometric offset.

Closure phases were computed from the complex bispectrum,

\begin{equation}
B=
V_{12}
V_{23}
V_{31},
\end{equation}

with the model closure phase given by

\begin{equation}
CP=
\arg(B).
\end{equation}

The squared residual vector was computed combining visibility amplitudes and closure phases,

\begin{equation}
\chi^2=
\sum_i
\left(
\frac{
V_i^{\rm mod}-V_i^{\rm obs}
}
{\sigma_{V,i}}
\right)^2
+
w_{\rm CP}
\sum_j
\left(
\frac{
CP_j^{\rm mod}-CP_j^{\rm obs}
}
{\sigma_{CP,j}}
\right)^2 ,
\end{equation}

where $w_{\rm CP}$ is an optional weighting factor applied to the closure-phase residuals.

The optimisation was performed in two stages. An initial solution was obtained using the \texttt{scipy.optimize.least\_squares} routine with parameter bounds. This solution was subsequently used to initialise an affine-invariant ensemble sampler implemented in \texttt{emcee}. Uniform priors were adopted within the allowed parameter ranges, and parameter estimates together with their uncertainties were derived from the median and the 16th and 84th percentiles of the marginalised posterior distributions.

For two-dimensional models, synthetic images corresponding to the best-fit brightness distributions were generated, allowing a direct visualisation of the continuum and line-emitting regions. 

The continuum emission observed with both PIONIER and GRAVITY is reasonably reproduced by an inclined Gaussian component together with a secondary unresolved source located at a projected separation of approximately 2.6–2.9\,mas. The geometric parameters derived from the fit are summarised in Table~\ref{tab:geomfits}, while the corresponding visibility curves and model images are shown in Figures~\ref{fig:pionier_geomfit} and \ref{fig:gravity_geomfit}. The inferred companion-to-primary flux ratio decreases from $\sim$0.18 in the H band to $\sim$0.06 in the K band, indicating that the relative contribution of the secondary component decreases towards longer wavelengths.

\begin{figure*}
\includegraphics[width=\textwidth]{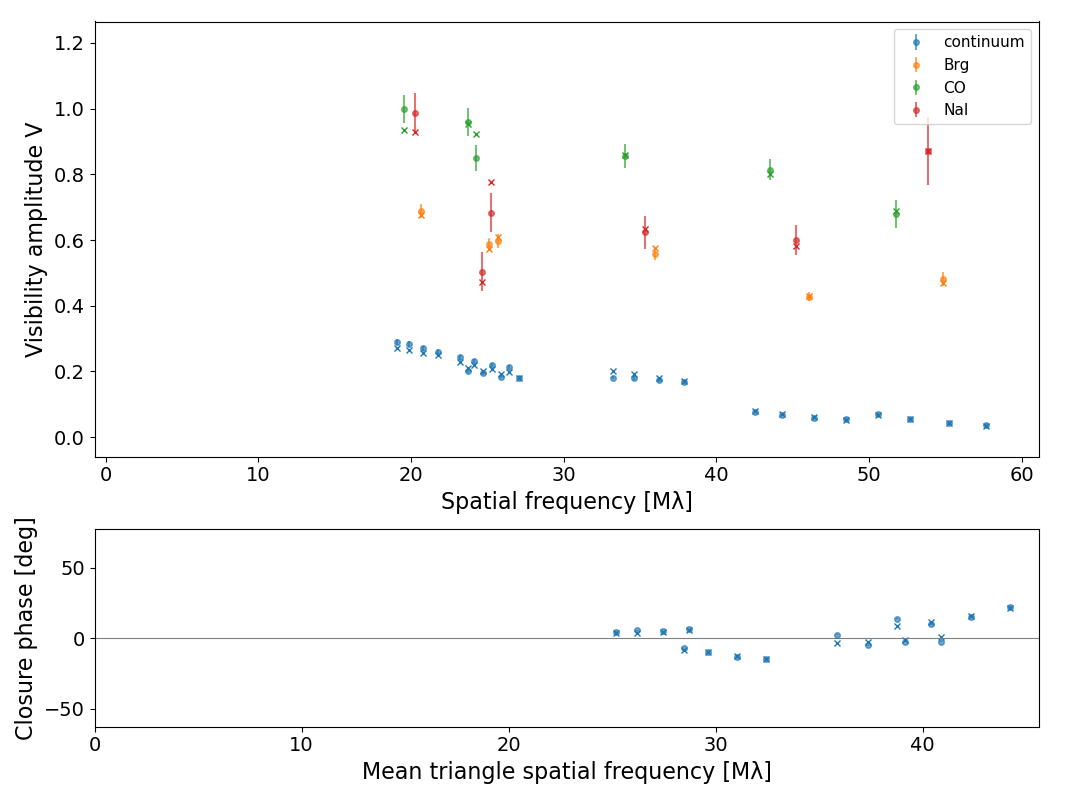}
\includegraphics[width=\textwidth]{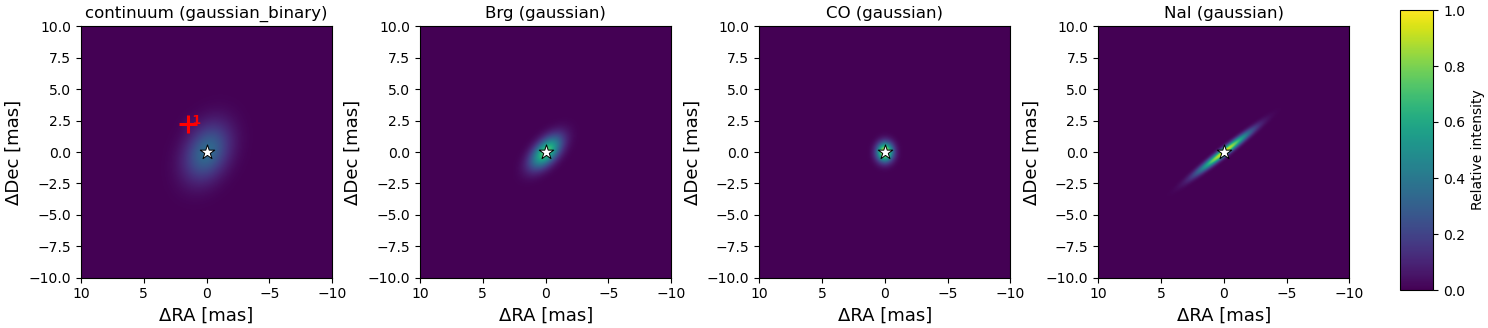}
\caption{Visibility and closure phases versus spatial frequency for the K-band continuum (blue dots) plus continuum corrected visibilities for the \brg (orange), \NaI(red) and CO (green).A 2D Gaussian model plus a binary is shown in the plot with blue crosses. An image of the fits is shown at the bottom of the figure.}
\label{fig:line_geomfit}
\end{figure*}

For the continuum-corrected line-emitting regions, the Br$\gamma$ emission is best reproduced by an inclined Gaussian with a FWHM of $2.49^{+0.22}_{-0.24}$\,mas, an inclination of $57.8^{+3.2}_{-4.0}\degr$, and a position angle of $-43.2^{+3.6}_{-2.8}\degr$. The Na,\textsc{i} emission is more extended, with a Gaussian FWHM of $4.09^{+0.30}_{-0.34}$\,mas, an inclination of $83.3^{+4.4}_{-5.0}\degr$, and a position angle of $-52.2^{+1.7}_{-1.8}\degr$. In contrast, the CO bandhead emission is best reproduced by a compact Gaussian with a FWHM of $1.21^{+0.11}_{-0.11}$\,mas, an inclination of $31.2^{+33.0}_{-21.3}\degr$, and a position angle of $-0.4^{+82.9}_{-139.0}\degr$. The corresponding fits are presented in Figure~\ref{fig:line_geomfit}.

\begin{table*}
\caption{Results of the MCMC geometric fitting. The quoted uncertainties correspond to the 16th and 84th percentiles of the posterior distributions.}
\label{tab:geomfits}
\centering
\begin{tabular}{l l c c c c c c}
\hline
Component &
Model &
Size [mas] &
$i$ [$^\circ$] &
PA [$^\circ$] &
Sep. [mas] &
$f_{\rm comp}$ &
$\chi^2_{\rm r}$\\
\hline

PIONIER continuum &
Gaussian+Binary &
$2.49^{+0.35}_{-1.21}$ &
$60.8^{+12.2}_{-4.7}$ &
$-34.2^{+37.2}_{-3.7}$ &
$2.89^{+6.01}_{-0.13}$ &
$0.18^{+0.03}_{-0.02}$ &
14.20 \\

GRAVITY continuum &
Gaussian+Binary &
$3.76^{+0.25}_{-0.58}$ &
$45.2^{+11.6}_{-10.0}$ &
$-24.8^{+40.0}_{-6.9}$ &
$2.61^{+3.24}_{-0.11}$ &
$0.06^{+0.01}_{-0.03}$ &
4.42 \\

Br$\gamma$ &
Gaussian &
$2.49^{+0.22}_{-0.24}$ &
$57.8^{+3.2}_{-4.0}$ &
$-43.2^{+3.6}_{-2.8}$ &
-- &
$0.73^{+0.03}_{-0.02}$ &
1.28 \\

Na\,{\sc i} &
Gaussian &
$4.09^{+0.30}_{-0.34}$ &
$83.3^{+4.4}_{-5.0}$ &
$-52.2^{+1.7}_{-1.8}$ &
-- &
$0.95^{+0.04}_{-0.05}$ &
1.93 \\

CO &
Gaussian &
$1.21^{+0.11}_{-0.11}$ &
$31.2^{+33.0}_{-21.3}$ &
$-0.4^{+82.9}_{-139.0}$ &
-- &
$0.97^{+0.02}_{-0.03}$ &
3.12 \\

\hline
\end{tabular}
\end{table*}

\subsection{PIONIER - Geometric models}
To model the PIONIER interferometric observables, we employed the PMOIRED package, which performs direct fitting of parametric brightness distributions to interferometric observables through a non-linear least-squares optimisation \citep{Merand2022}. A series of increasingly complex geometrical models was explored to reproduce the observed visibilities and non-zero closure phases. We initially considered centro-symmetric geometries consisting of a single Gaussian, uniform disc, or ring component. Although these models reproduced the overall decrease in the visibility amplitudes, they systematically failed to account for the measured closure phases, indicating that the H-band continuum brightness distribution is asymmetric.

A secondary unresolved component was therefore introduced, resulting in Gaussian+binary, disc+binary, and ring+binary models. Among these, the inclined Gaussian+binary model provides the best overall agreement with the observations and is adopted as the preferred representation of the H-band continuum emission. The best-fitting model consists of an inclined Gaussian with a FWHM of $8.7\pm3.7$\,mas ($11.57\pm4.92$\, au assuming a distance of 1.33 kpc), an inclination of $69\pm12^{\circ}$, a projected major-axis position angle of $152\pm9^{\circ}$ and a disc flux of $0.66\pm0.16$. On top of that an unresolved binary is added in the model with a secondary-to-primary flux ratio of $0.322\pm0.053$ and a projected separation of $2.41\pm0.17$\,mas ($3.20\pm0.17$\, au) and a position angle of $120.0\pm0.13^{\circ}$.

\begin{figure*}
\includegraphics[width=\textwidth]{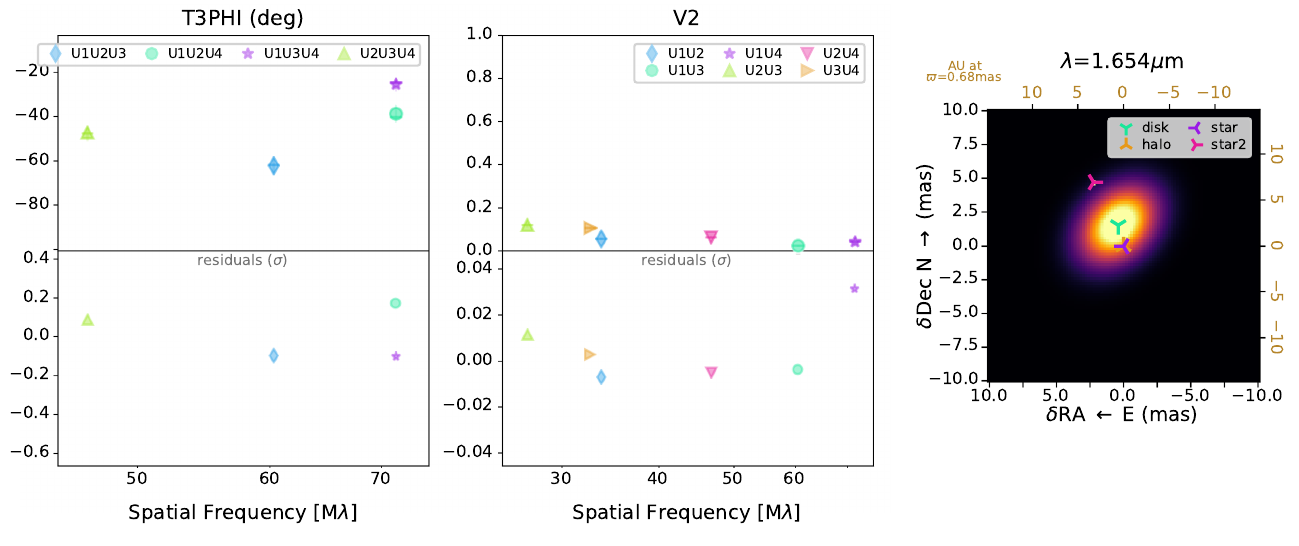}
\caption{Left: PIONIER squared visibilities (V$^2$) and closure phases plotted as a function of baseline length at $1.66,\mu$m. The best-fitting PMOIRED model is overplotted in red. Right: Image of the corresponding best-fitting PMOIRED model.}
\label{fig:pionier_obs}
\end{figure*}

The inferred binary separation agrees well with the initial geometric fitting, which yielded a separation of $2.89^{+6.01}_{-0.13}$\,mas (Table~\ref{tab:geomfits}). This agreement indicates that the presence of a close companion-like component is robust against the adopted fitting methodology. The comparison between the model and the observations shows excellent agreement, with only small residuals and no significant systematic trends in either the visibility amplitudes or the closure phases. The best-fitting model and the corresponding residuals are shown in Fig.~\ref{fig:pionier_obs}, while the fitted parameters are summarised in Table~\ref{tab:pmoired_continuum}.

\subsection{GRAVITY}

\subsubsection{The {\it K-}band continuum}
\label{models:K-band continuum}

To model the GRAVITY {\it K}-band continuum interferometric observables, we explored a sequence of increasingly complex geometrical models. We first considered simple centro-symmetric geometries, including Gaussian and ring models. An example of a Gaussian fit is shown in Fig.~\ref{fig:gravity_geomfit}, where a two-dimensional Gaussian, together with an over-resolved component to account for the resolved background emission, was fitted to the visibilities. This model provides an initial estimate of the characteristic continuum size ($\sim$2.8\,mas), but fails to reproduce the observed closure phases, yielding a reduced $\chi^2_{\rm r}>100$. This indicates that the continuum brightness distribution is asymmetric and cannot be described by a simple centro-symmetric model.

More complex models were therefore investigated. Among these, both a ring-only model and a ring+binary model provided acceptable representations of the continuum emission. Interestingly, the initial Bayesian geometric fitting also recovered a binary solution (Table~\ref{tab:geomfits}), indicating that the asymmetric continuum brightness distribution can also be represented by a binary-like geometry. The best-fitting PMOIRED ring+binary model consists of an inclined ring with an outer diameter of $5.01\pm0.16$\,mas ($6.66\pm0.21$\, au) and a fixed inclination of $18.0^{\circ}$, together with an unresolved secondary component having a flux fraction of $0.51\pm0.38$. The fitted companion position is $(x,y)=(0.49\pm0.30\,,1.48\pm0.11)$\,mas relative to the primary. However, this model does not improve the fit relative to the simpler ring-only model ($\chi^2_{\rm r}=10.81$ compared to 8.32) and could not be extended consistently to reproduce the spectrally dispersed line observables. We therefore adopt the single-ring model for the remainder of the analysis.

The preferred model consists of an unevenly illuminated inclined ring together with an extended disc component to account for the over-resolved background emission. The best-fitting ring has an inner diameter of $3.09\pm1.15$\,mas ($4.10\pm1.52$\, au), an outer diameter of $5.80\pm0.23$\,mas ($7.71\pm0.40$\, au), an inclination of $40.79\pm3.04^{\circ}$, and a projected major-axis position angle of $158.72\pm5.46^{\circ}$, with a reduced $\chi^2_{\rm r}=8.32$. The best-fitting model is shown shown in Fig.~\ref{fig:M8_PMOIRED-fits}, while the fitted parameters are summarised in Table~\ref{tab:pmoired_continuum}.

\subsubsection{The \brg\, \NaI\ and CO emitting regions}

Having established the preferred continuum model, we subsequently modelled the spectrally dispersed interferometric observables across the \brg, \NaI, and CO lines using PMOIRED. Unlike the Bayesian geometric modelling described above, these fits were performed directly on the observed spectrum, squared visibilities, differential phases, and closure phases without subtracting the continuum contribution. The adopted continuum model was combined with a parametric model for the line-emitting region, allowing the continuum and line emission to be fitted simultaneously. The spatial distribution of each line-emitting region was represented by a Gaussian brightness distribution, while the spectral line profiles were modelled using a Lorentzian profile for the \brg\ line, Gaussian profiles for the \NaI\ doublet, and truncated exponential profiles for the CO bandheads.

The \brg\ emitting region is best reproduced by a centred Gaussian with a FWHM of $2.39\pm0.06$\,mas. The \NaI\ emitting region is also well described by a Gaussian with a FWHM of $2.85\pm0.14$\,mas. Finally, the CO bandhead emission is best fitted by a compact Gaussian with a FWHM of $1.28\pm0.08$\,mas. Although more complex spatial geometries were explored, the Gaussian models provide the best overall description of the spectrally dispersed interferometric observables for all three tracers.

\begin{figure*}
\includegraphics[width=0.91\textwidth]{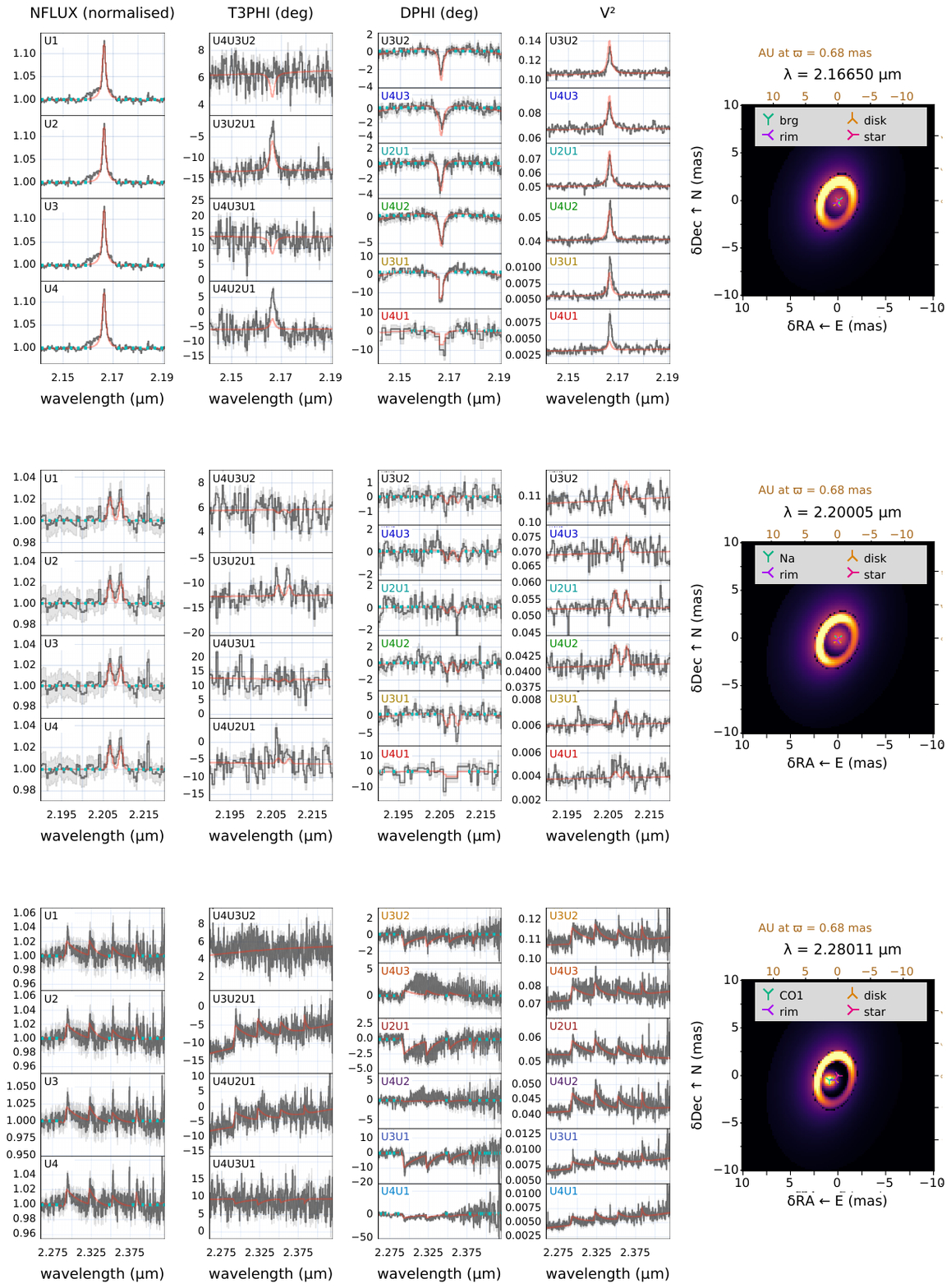}
\caption{GRAVITY interferometric observables of M8EIR. All spectra are normalised to the continuum. From left to right, the columns show the spectrum, closure phases (T3PHI), differential phases (DPHI), and squared visibilities (V2). From top to bottom, the rows correspond to the \brg\ line, the \NaI\ doublet, and the CO bandheads. The best-fitting PMOIRED models are overplotted in red, and the corresponding model images are shown to the right of each row.}
\label{fig:M8_PMOIRED-fits}
\end{figure*}

The best-fitting PMOIRED models successfully reproduce the observed spectra, squared visibilities, differential phases, and closure phases, as shown in Fig.~\ref{fig:M8_PMOIRED-fits}. The corresponding best-fitting parameters are summarised in Table~\ref{tab:pmoired_lines}. Consistent with the Bayesian geometric modelling, the PMOIRED results show that the \brg, \NaI, and CO bandhead emission all originate interior to the dusty continuum ring, with the characteristic size decreasing from the \NaI\ emitting region to \brg\ and finally to the CO bandhead emission.

\begin{table*}
\caption{Best-fitting PMOIRED model parameters for the continuum interferometric observations. Sizes correspond to the inner and outer diameters for the ring model and the FWHM for the disc model. The inclination of the K-band continuum + binary model was fixed during the fit. For binary models, the fitted companion position is given by the $(x,y)$ offsets  relative to the primary.}
\label{tab:pmoired_continuum}
\centering
\scalebox{0.90}{
\begin{tabular}{l l c c c c c c}
\hline\hline
Region &
Model &
Size (mas) &
$i$ ($^\circ$) &
PA ($^\circ$) &
Binary position (mas) &
$f_{\rm bin}$ &
$\chi_{\rm r}^{2}$ \\
\hline

K-band continuum &
Ring &
$3.09\pm1.15$--$5.80\pm0.23$ &
$40.79\pm3.04$ &
$158.72\pm5.46$ &
-- &
-- &
8.32 \\

K-band continuum + binary &
Ring + binary &
$5.01\pm0.16$ &
40.0 (fixed) &
$-41.6\pm78.3$ &
$(0.49\pm0.30,\ 1.48\pm0.11)$ &
$0.51\pm0.38$ &
10.81 \\

H-band continuum &
Disc + binary &
$8.70\pm3.70$ &
$69.0\pm12.0$ &
$152.0\pm9.0$ &
$(1.20\pm0.05,\ 2.07\pm0.06)$ &
$0.322\pm0.053$ &
3.11 \\

\hline
\end{tabular}}
\end{table*}

\begin{table}
\caption{Best-fitting PMOIRED model parameters for the line-emitting regions. The quoted sizes correspond to the Gaussian FWHM.}
\label{tab:pmoired_lines}
\centering
\begin{tabular}{l c c c}
\hline\hline
Line &
FWHM (mas) &
FWHM (au) &
$\chi_{\rm r}^{2}$ \\
\hline
\brg  & $2.39\pm0.06$ & $3.18\pm0.08$ & 32.8 \\
\NaI  & $2.85\pm0.14$ & $3.79\pm0.19$ & 3.7 \\
CO    & $1.28\pm0.08$ & $1.70\pm0.11$ & 7.3 \\
\hline
\end{tabular}
\end{table}

\section{Discussion}
\subsection{The dust continuum}
The circumstellar environment of M8EIR in the {\it K}-band is best reproduced by an inclined, unevenly illuminated ring with an inner diameter of $4.1\pm1.5$\,au and an outer diameter of $7.7\pm0.3$\,au. The asymmetric illumination is oriented towards the north-west, approximately along the direction of the molecular CO outflow identified by \citet{Mitchell1992}. Although a ring+binary model was also explored, the single-ring model provides the best overall description of the continuum emission and is therefore adopted throughout this work.

The PIONIER H-band observations are best reproduced by an inclined Gaussian together with an unresolved secondary component at a projected separation of $2.41\pm0.17$\,mas ($3.20\pm0.23$\,au). The extended continuum component has a FWHM of $8.7\pm3.7$\,mas ($11.57\pm4.92$\,au), indicating that the H-band continuum emission is more extended than the {\it K}-band continuum. Although both the Bayesian geometric modelling and PMOIRED recovered a binary-like solution for the {\it K}-band continuum, the corresponding PMOIRED model does not improve the fit over the simpler ring model and could not be extended consistently to reproduce the interferometric observables across the three spectral lines. We therefore adopt the single-ring model for the remainder of the analysis, while noting that the H-band data independently require an additional unresolved component.

Previous mid-infrared interferometric studies probe substantially larger spatial scales than the present observations. Using VLTI/MIDI observations together with radiative transfer modelling, \citet{Frost2021} found that the data are best reproduced by a flared disc with an inner cavity of approximately 20\,au in radius. Similarly, fitting a two-dimensional Gaussian together with an over-resolved component to the MIDI data at 10\,$\mu$m, \citet{Boley2013} derived a characteristic diameter of 22\,mas ($\sim29$\,au at a distance of 1.33\,kpc), with the major axis aligned with the molecular CO outflow \citep{Mitchell1992}. In contrast, \citet{Linz2009} concluded from MIDI observations that the contribution of a circumstellar disc is likely to be negligible, while \citet{Koumpia2021}, using synthetic {\it K}-band images generated from the radiative transfer models of \citet{Frost2021}, inferred a nearly face-on disc with a radius of approximately 30\,mas.

The smaller characteristic size measured in our near-infrared observations is expected, as the H- and {\it K}-band continuum probe the innermost hot circumstellar material, whereas the N-band observations trace cooler dust at larger radii. The difference in the inferred inclination may similarly reflect both the different wavelength regimes and the different modelling approaches employed. The larger characteristic size of the H-band continuum compared to the {\it K}-band continuum is consistent with an increased contribution from scattered light and hot gaseous emission, while the {\it K}-band continuum is dominated by thermal emission from hot dust close to the sublimation rim. The alignment between the brightest region of the {\it K}-band ring and the molecular CO outflow is intriguing, although the present observations do not allow us to determine whether this reflects a physical connection with the outflow cavity or simply an asymmetric illumination pattern of the inner dust rim.

\subsection{\brg\ emission}

From the GRAVITY observations of M8EIR, the \brg\ emission originates from a region well within the {\it K}-band dust continuum ring. Both the initial geometric modelling and the simultaneous PMOIRED modelling consistently place the \brg\ emission interior to the dust sublimation rim. The high spectral resolution IGRINS data reveal an asymmetric emission line, which has earlier been interpreted to be due to blue-shifted absorption \citep{Bunn1995}. The \brg\ line is one of the key diagnostics for YSOs in the {\it K}-band. In low-mass stars, it primarily traces magnetospheric accretion \citep{Garcia-Lopez2020,Bouvier2020}, whereas in intermediate-mass stars the emission is more extended but still contained within the dust region, tracing the disc or the disc–wind interface \citep[e.g.,][]{Caratti2015,Ellerbroek2015,Garcia-Lopez2015}. In massive young stars, \brg\ appears to originate close to or within the continuum region and can probe the disc, the disc wind, or the base of a jet \citep{Davies2010,Caratti2016,Koumpia2021}. 

The interferometric and kinematic information together provide a more complete picture of the circumstellar environment. The velocity extent of the \brg\ emission in M8EIR was determined at 5\% of the peak line intensity above the continuum, yielding velocities of $-265$\,km\,s$^{-1}$ and $+330$\,km\,s$^{-1}$for the blue and red wings, respectively. These values were measured directly from the continuum-normalised line profile, using linear interpolation between adjacent spectral points (see Fig.~\ref{fig:IGRINS_Brg+NaI_vlsr}). 
Adopting half of the FWHM ($\sim1.6$\,au) as the characteristic radius of the \brg-emitting region, we estimate a local escape velocity of $\sim120$\,km\,s$^{-1}$, considerably lower than the velocities measured in the line wings ($-265$ and $+330$\,km\,s$^{-1}$). These velocities correspond to the adopted 5\% intensity threshold and do not necessarily represent the maximum velocities of the emitting gas. However, the Gaussian FWHM provides a characteristic size of the emitting region and does not establish where the high-velocity emission originates. Therefore, the comparison with the escape velocity at this radius alone cannot determine whether the gas is gravitationally unbound. The high velocities could also arise from gas at smaller radii, where the escape velocity is higher. Further support for a wind/outflow contribution comes from the GRAVITY spectroastrometric analysis (Fig. \ref{fig:shifts}, top panel), which reveals \brg\ photocentre displacements along a direction approximately perpendicular to the projected disc orientation. The combination of the broad emission wings and the spectroastrometric displacements is consistent with a wind/outflow contribution. However, the overlapping distributions of the blue- and redshifted photocentres do not allow us to unambiguously distinguish between different kinematic components, and a contribution from disc-related material cannot be excluded. Furthermore, the relatively high reduced $\chi^2$ of 32.8 obtained from the PMOIRED Gaussian fit suggests that this simple geometric model may not fully capture the complexity of the \brg-emitting region.

This picture is consistent with other MYSOs, where \brg\ emission often arises from a combination of disc and outflow components. In IRAS13481$-$6124, interferometric studies reveal compact \brg\ emission compared to the dust continuum, with line profiles indicative of high-velocity outflows aligned with the jet axis \citep{Caratti2016}. Surveys of MYSOs suggest that \brg\ frequently traces disc winds or the base of jets rather than purely bound material \citep{Koumpia2021}. Integral-field spectroscopy and spectroastrometry further demonstrate that \brg\ can contain both low-velocity disc components and higher-velocity outflowing gas \citep[e.g. S106 and IRAS18151$-$1208,][]{Murakawa2013,Hsieh2021}, emphasising that a single component is often insufficient to explain the observed line profiles \citep{Pomohaci2017}. 

In summary, the \brg\ emission in M8EIR fits naturally into this framework: the broad, high-velocity component and apparent blueshifted absorption support a wind/outflow origin, while lower-velocity contributions from the disc may coexist. The combination of interferometric observations and high-resolution spectroscopy therefore favours a scenario in which \brg\ traces outflowing gas from the inner circumstellar environment, potentially alongside a contribution from the inner disc.

\subsection{\NaI\ emission}

The sodium doublet emission at 2.206 and 2.209\,$\mu$m has been previously detected in evolved stars \citep{Hanson1996,Oudmaijer2013,Koumpia2022} as well as in MYSOs \citep{Porter1998,Pomohaci2017,Koumpia2023}. Its origin remains debated, in part because it can co-exist with the Br$\gamma$ line despite the low ionisation potential of sodium (5.1~eV). \citet{Koumpia2023} were the first to spatially resolve the sodium emission in a MYSO, finding that it arises from the dust-free inner disc very close to the star (1.66\,mas), along with CO emission. In a medium-resolution survey of 36 MYSOs, the \NaI\ doublet was detected in most sources that also display CO bandhead emission \citep[e.g.,][]{Pomohaci2017}, indicating that similar physical conditions are required. Since CO bandhead emission is associated with the inner gaseous disc, a co-spatial origin of the \NaI\ emission strengthens the interpretation that it traces the innermost disc regions.

After IRAS 13481-6124 \citep{Koumpia2023}, this is the second MYSO where the \NaI\ emission has been spatially resolved and the first for which both differential and closure phase signals are detected across the lines. Both the Bayesian geometric modelling and the simultaneous PMOIRED modelling place the \NaI\ emission well within the dust continuum ring. The PMOIRED modelling is best reproduced by a Gaussian emitting region with a FWHM of $2.85\pm0.14$\,mas ($3.79\pm0.19$\,au). High-resolution spectra obtained with IGRINS ($R\sim45,000$) resolve the two lines, with line-to-continuum ratios of 1.06 and 1.05, and full widths at half maximum of 7.7\,\AA\ (104.5\,km\,s$^{-1}$) and 6.9\,\AA\ (93.8\,km\,s$^{-1}$) (see Fig.~\ref{fig:IGRINS_Brg+NaI_vlsr}). A double Gaussian profile of equal width fits both lines well, suggesting that both transitions trace the same kinematic region and share similar physical conditions, although the slight double-peaked structure is not fully resolved.

Comparing the emission regions of the different tracers, we find the \NaI\ emission is similar in size to the \brg\ emitting region, while both originate from a larger region than the CO bandhead emission. Together with the frequent detection of \NaI\ in sources that also exhibit CO bandhead emission, this suggests that the three tracers probe closely related regions of the inner gaseous disc, although they likely sample different densities and excitation conditions. The combination of their spatial distribution and kinematic properties therefore provides a coherent picture of the structure of the innermost gaseous environment of M8EIR.

\subsection{CO molecular gas emission}

The CO bandhead emission in M8EIR is spatially resolved by both the initial geometric modelling and the PMOIRED modelling, with both approaches yielding a compact Gaussian emitting region with a characteristic FWHM of $\sim$1.2–1.3\,mas. Additionally, LTE modelling of the high-resolution IGRINS spectrum indicates that the CO emission arises from a disc extending from 1 to 3\,au, demonstrating good agreement between the interferometric and spectroscopic analyses and strongly supporting the interpretation that the CO bandhead traces the hot, dense gaseous disc located well within the dust sublimation rim (see Section \ref{sec:COmodel} for more details on the LTE modelling).

The LTE disc modelling further indicates that the CO emission arises from relatively warm ($T\approx3000$\,K) and dense gas ($N_{\rm CO}=4.4\times10^{20}\,\rm cm^{-2}$), consistent with the physical conditions commonly inferred for the inner discs of MYSOs. Such temperatures are characteristic of CO bandhead-emitting regions and are consistent with heating of the inner gaseous disc through a combination of stellar irradiation and viscous heating associated with ongoing accretion. The high CO column density implies efficient self-shielding against photodissociation, allowing CO molecules to survive in the intense radiation field of the central massive star. The shape of the CO bandhead profile is consistent with emission originating in a rotating disc, where the line broadening is dominated by Keplerian motion in the inner gaseous region with a projected rotational velocity of $v\sin i\approx30$\,km\,s$^{-1}$. Although the model reproduces the overall shape of the CO bandheads, some discrepancies remain at wavelengths longer than approximately 2.34\,µm, where the observed spectrum lies slightly above the model. These differences may arise from uncertainties in the continuum subtraction, which becomes increasingly challenging towards the higher vibrational bandheads, combined with stronger telluric contamination at these wavelengths. Limitations of the LTE model, such as the assumed radial temperature and column-density distributions, may also contribute to these discrepancies.

To date, M8EIR represents only the fourth MYSO in which the CO bandhead emission has been spatially resolved with near-infrared interferometry \citep{GRAVITY_Caratti2020,Koumpia2023,Koumpia2024}. The combination of spectro-interferometric observations with high-resolution spectroscopy provides a powerful means of probing both the spatial structure and the kinematics of the innermost au-scale regions of massive protostellar discs. Previous LTE modelling of high-resolution CRIRES spectra ($R\sim30,000$) for a sample of 20 MYSOs revealed the presence of compact gaseous discs on au scales \citep{Ilee2013}. In particular, \citet{Ilee2013} modelled the CO bandhead emission of M8EIR with a nearly face-on disc ($i\sim14^{\circ}$) extending from an inner radius of $\sim1.5$\,au to $\sim54$\,au. While the inferred inner radius is in good agreement with our results, the larger outer radius may reflect differences in the spectral coverage and modelling assumptions, as well as the additional spatial constraints provided by the interferometric observations. Spectral modelling is sensitive to emission originating over a broad range of disc radii, whereas the interferometric observations primarily constrain the characteristic size of the brightest CO-emitting region. In addition, the LTE modelling presented here includes multiple CO bandheads, whereas \citet{Ilee2013} modelled only the first bandhead. The inclusion of several bandheads provides additional constraints on the temperature, column density, and radial extent of the emitting gas, which may explain why our modelling favours a more compact CO-emitting region. Taken together, the PMOIRED analysis and LTE modelling provide a coherent picture in which the CO bandhead emission traces a compact, rotating, hot, and dense gaseous disc extending over the innermost few astronomical units of M8EIR.

\subsection{Binarity of MYSOs}

As mentioned in the Introduction, multiplicity in Massive Young Stellar Objects is large. Statistical studies probing relatively large samples that are almost by implication only sensitive to relatively large separations of 300-400 au or more   (\citealt{Shenton2024, Bordier2024, Pomohaci2019}), return binary fractions of order 50\%. Observations capable of detecting companions at smaller separations such as ESO's VLTI or ALMA still only find companions at distances of order 100au or larger  (e.g. \citealt{Kraus2017, ZhangTan2019, Koumpia2019, Koumpia2021, Li2025}).  To date the closest resolved MYSO binaries have separations of 30-50 au \citep{Koumpia2019}. It should be noted, however, that the optical/near-infrared interferometry (\citealt{Kraus2017, Koumpia2019, Koumpia2021}) would allow binaries at separations up to an order of magnitude smaller than observed to be detected. To this we add that closer binaries around massive stars have been detected. For example, the VLTI studies by \citet{Tramper2026} and \citet{Frost2025} who targeted Main Sequence O and B-stars respectively detected many companions at separations well below a few dozen au.    
With the detection of a companion to M8E IR at a separation of $\sim$3.2\,au, we now report the tightest resolved MYSO binary system observed. 
 
What does this new detection mean in the context of massive binary formation?  Taking into account the modest numbers of VLTI observations of MYSO binaries, it could be argued that the data are consistent with the binary statistics reported in the VLTI studies mentioned above, despite there only being 1 such binary at less than 10 au, and most having separations of orders dozens to even hundreds of au.
However,  many Main Sequence OB stars are found to be in  tighter, radial velocity (RV) variable, binaries  (eg \citealt{Chini2012,Sana2013}), even when only considering radial velocity variations larger than 20-50 kms$^{-1}$. In contrast, the number of RV variable MYSOs determined using the Br$\gamma$ emission line is 0\% \citep{Shenton2023} when applying the above-mentioned RV cuts.  

The observational picture that does seem to emerge is that in the early stages of their evolution, massive stars are predominately found in wide binary systems with only a few closer-in companions such as in M8E IR. Further secular evolution hardens the binaries to their current configurations. A similar conclusion was drawn using velocity dispersions - indicative of radial velocity variability - in clusters as a function of age  (\citealt{Ramirez2021,Ramirez2024}). This picture seems now to be supported from a theoretical perspective; the recent simulations \citet{Chon2026} initially form relatively wide massive binaries at best, and subsequent migration results in the closer binaries. 

The question that one could then ask is how come that the massive protostar M8E IR is in such a tight binary? After all it is still in its early evolutionary phases. Based on  a number of observational characteristics, \citet{Frost2021ApJ} proposed an evolutionary sequence among a sample of MYSOs. Crudely speaking objects with $H_2$ emission indicative of molecular outflows fall into the earlier category, while objects with predominately Br$\gamma$ emission revealing the onset of H{\sc ii} regions fall into the more evolved category. Although the sample sizes are small, M8E IR was classified by \citet{Frost2021ApJ} to be a member of the more evolved category, suggesting the hardening can take place during the MYSO phase. In this context, it is pertinent to note the study of \citet{Apai2007} who studied less active, and thus possibly more evolved, MYSOs and could measure their RV from absorption lines. They found 2 objects with significant RV variations, implying a RV variable fraction of 12.5\%, also suggesting the hardening can occurs during this stage.  Larger statistical samples of both evolutionary phases and binarity, including separations, are necessary to see whether this is a general conclusion to be drawn. 

\section{Conclusions}

We present a multi-technique study of the massive young stellar object M8EIR (RAFGL\,2059), combining VLTI/PIONIER and VLTI/GRAVITY interferometry with high-resolution IGRINS spectroscopy. The interferometric data were analysed using both initial geometric modelling and PMOIRED, while the CO bandhead emission was modelled with an LTE disc model. M8EIR is only the second MYSO with spatially resolved Na\,{\sc i} emission and the first to show clear differential and closure phase signals across this line, while it represents the fourth case of spatially resolved CO bandhead emission.

Our main results can be summarised as follows:

\begin{enumerate}
\item The {\it K}-band continuum is spatially resolved and is best reproduced by an inclined, unevenly illuminated ring with an inner diamter of $3.09\pm1.15$\,mas ($4.10\pm1.52$\,au) and an outer diamter of $5.80\pm0.23$\,mas ($7.71\pm0.40$\,au, consistent with the expected location of the dust sublimation rim.

\item The {\it H}-band continuum is best described by an inclined Gaussian together with an unresolved companion at a projected separation of $2.41\pm0.17$\,mas ($3.20\pm0.23$\,au), making M8EIR the closest resolved MYSO binary identified to date. Although a binary solution was also recovered for the {\it K}-band continuum, the simpler ring model provides the best overall description of the continuum and the interferometric observables across the three spectral lines. This result demonstrates that close companions can already be present during the MYSO phase.

\item The Br$\gamma$ emission originates well within the dust sublimation rim. Both the initial geometric modelling and the PMOIRED modelling consistently locate the emitting region interior to the dust continuum, while the combination of interferometry and high-resolution spectroscopy indicates that the emission probably originates from disc wind or the base of a jet with without excluding some origin from the disc.

\item The Na\,{\sc i} emission also originates well within the dust sublimation rim. This is the first detection of both differential and closure phase signals across the Na\,{\sc i} doublet in a MYSO. Together with the spatially resolved interferometric observations, these measurements provide strong constraints on the origin of the neutral sodium emission in the inner gaseous disc.

\item The CO bandhead emission traces the innermost gaseous disc. The Bayesian geometric modelling, PMOIRED analysis, and LTE modelling independently converge on a compact emitting region extending over the innermost few astronomical units. The LTE modelling indicates that the emission arises from warm ($T\approx3000$\,K), dense gas in Keplerian rotation, providing a self-consistent picture of the molecular disc interior to the dust sublimation rim.
\end{enumerate}

Taken together, these results provide a coherent picture of the inner few astronomical units of M8EIR, in which the dust continuum, ionised gas, neutral atomic gas, and molecular gas trace complementary components of the circumstellar environment. The remarkable agreement between the Bayesian geometric modelling, the interferometric modelling with PMOIRED, and the LTE modelling of the CO bandhead demonstrates the power of combining spectro-interferometry with high-resolution spectroscopy and complementary modelling techniques to probe the structure and kinematics of the innermost regions of massive young stellar objects.

Finally, we draw attention to the very suggestive lack of MYSOs in close binaries.  If confirmed using larger samples,  a strong secular evolution leading to the much higher fractions of close binaries observed in their Main Sequence counterparts, would turn out to be a major ingredient in our understanding of the formation of massive binary systems.

\section*{Acknowledgements}
      This work was supported by the Science and Technology Facilities Council (STFC) through grant awards ST/X001016/1 and ST/T000287/1. Based on observations collected at the European Southern Observatory under ESO programmes 111.24GV.002 (PIONIER) and 0103.C-0347(E) (GRAVITY). This research has made use of the Jean-Marie Mariotti Center OiDB service available at http://oidb.jmmc.fr.
      Based on observations obtained at the international Gemini Observatory, a program of NSF NOIRLab, which is managed by the Association of Universities for Research in Astronomy (AURA) under a cooperative agreement with the U.S. National Science Foundation on behalf of the Gemini Observatory partnership: the U.S. National Science Foundation (United States), National Research Council (Canada), Agencia Nacional de Investigaci\'{o}n y Desarrollo (Chile), Ministerio de Ciencia, Tecnolog\'{i}a e Innovaci\'{o}n (Argentina), Minist\'{e}rio da Ci\^{e}ncia, Tecnologia, Inova\c{c}\~{o}es e Comunica\c{c}\~{o}es (Brazil), and Korea Astronomy and Space Science Institute (Republic of Korea). This work used the Immersion Grating Infrared Spectrometer (IGRINS) with program ID GS-2024A-Q-208 that was developed under a collaboration between the University of Texas at Austin and the Korea Astronomy and Space Science Institute (KASI) with the financial support of the Mt. Cuba Astronomical Foundation, of the US National Science Foundation under grants AST-1229522 and AST-1702267, of the McDonald Observatory of the University of Texas at Austin, of the Korean GMT Project of KASI, and Gemini Observatory. Maria Koutoulaki acknowledges support from the UKRI and the Joint ALMA Observatory Visitor Program.A.C.G. acknowledges support from PRIN-MUR 2022 20228JPA3A “The path to star and planet formation in the JWST era (PATH)” funded by NextGeneration EU and by INAF-GoG 2022 “NIR-dark Accretion Outbursts in Massive Young stellar objects (NAOMY)” and Large Gran INAF-2024 “Spectral Key features of Young stellar objects: Wind-Accretion LinKs Explored in the infraRed (SKYWALKER)”. Y.I. B has received funding from the European Research Council (ERC) under the European Union's Horizon Europe research and innovation programme(grant agreement No. 101053020, project Dust2Planets, PI: F. Ménard



\bibliographystyle{mnras}
\bibliography{references} 

\appendix 

\section{ MCMC interferometric modelling}
Plots of the initial MCMC interferometric modelling for the H- and K-band continuum.
\begin{figure*}
\includegraphics[width=\textwidth]{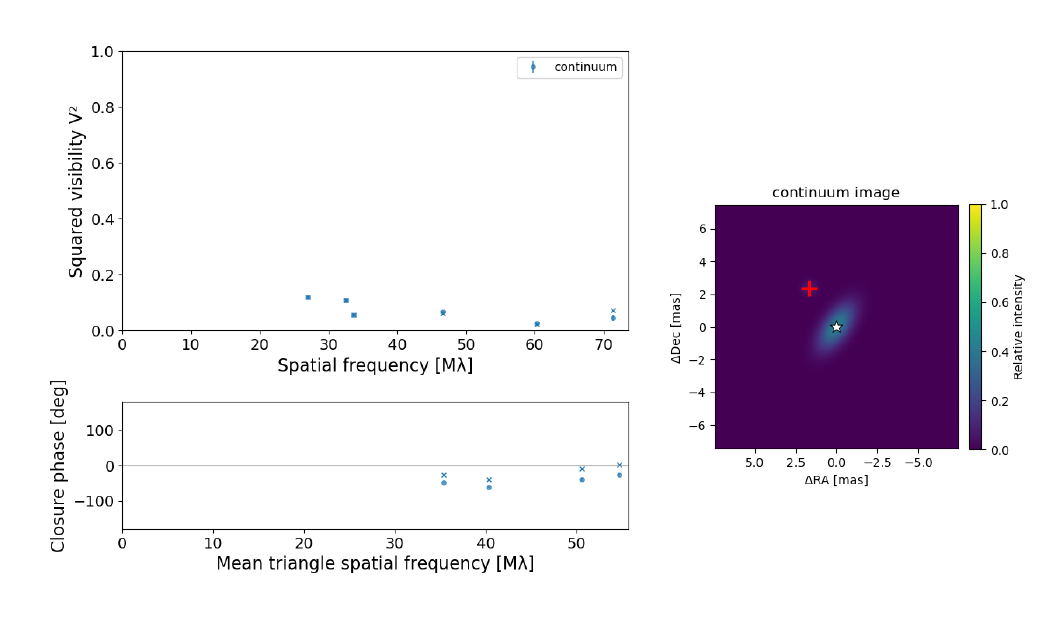}
\caption{Visibility and closure phases versus spatial frequency for the H-band continuum (blue dots). A 2D Gaussian model plus a binary is shown in the plot with blue crosses. An image of the fit is shown on the right.}
\label{fig:pionier_geomfit}
\end{figure*}
\begin{figure*}

\includegraphics[width=\textwidth]{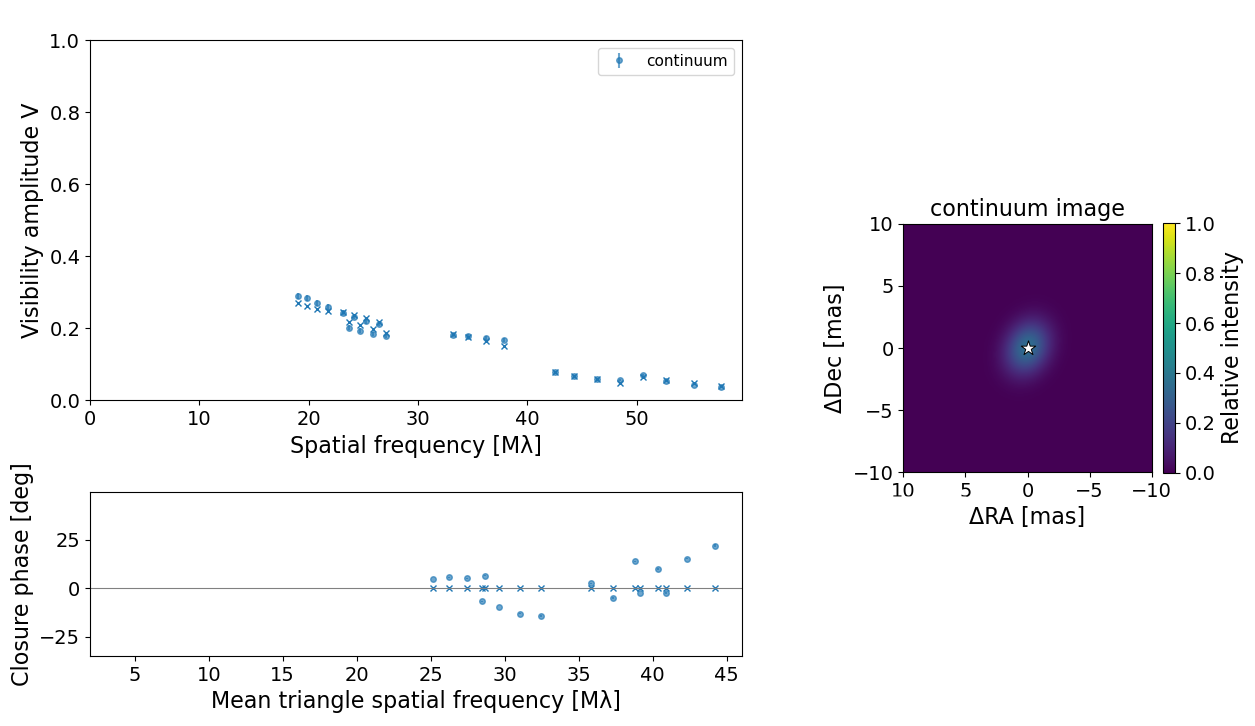}
\includegraphics[width=\textwidth]{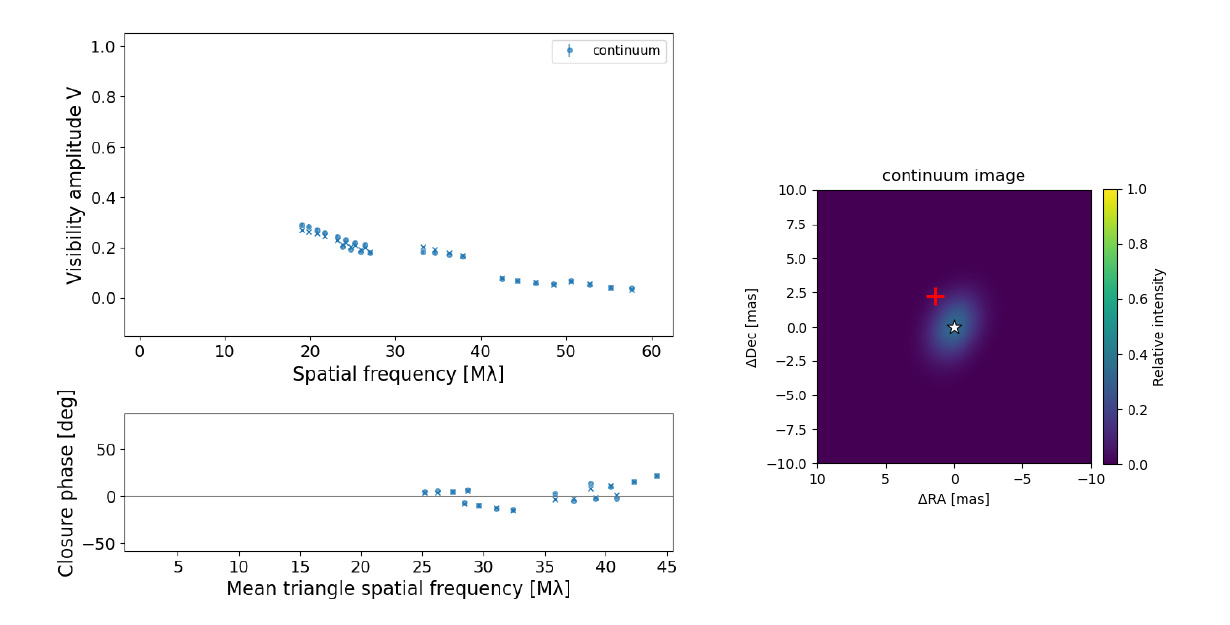}
\caption{Visibility and closure phases versus spatial frequency for the K-band continuum (blue dots). A 2D Gaussian model is shown on the left and a 2D Gaussian model plus a binary is shown on the right (blue crosses). An image of the fit is shown next to each fit.}
\label{fig:gravity_geomfit}
\end{figure*}
\section{Line displacements} 
 The differential phase data provide us with more spatial information than the visibilities making it a more accurate way of estimating the geometrical properties (e.g., Fig.\,\ref{fig:M8_NaI}, $middle\ panel$). As a first step, the continuum contribution was removed from the observed visibility values.
 The continuum-subtracted  differential phase ($\Delta \phi$) at any wavelength within the line is computed following the expression \citep{Weigelt2007}:
\begin{equation}
\sin(\Delta\Phi)=\sin(\Phi)\cdot \dfrac{|F_\mathrm{{tot}}V_\mathrm{{tot}}|}{|F_\mathrm{{line}}V_\mathrm{{line}}|},
\label{eq:phi}
\end{equation}
with the symbols as in Eq.~\ref{eq:vline}. 
The displacement of the photocenter of the emission at any given wavelength  $\delta$ is then computed as:
\begin{equation}
\delta = -\Delta \Phi {{\lambda}\over{2 \pi B}},
\end{equation}
where $B$ is the length of the baseline. 

The $\delta$ values computed can then be projected on the plane of the sky to determine where the emission is coming from. 

\begin{figure}
\includegraphics[width=\columnwidth]{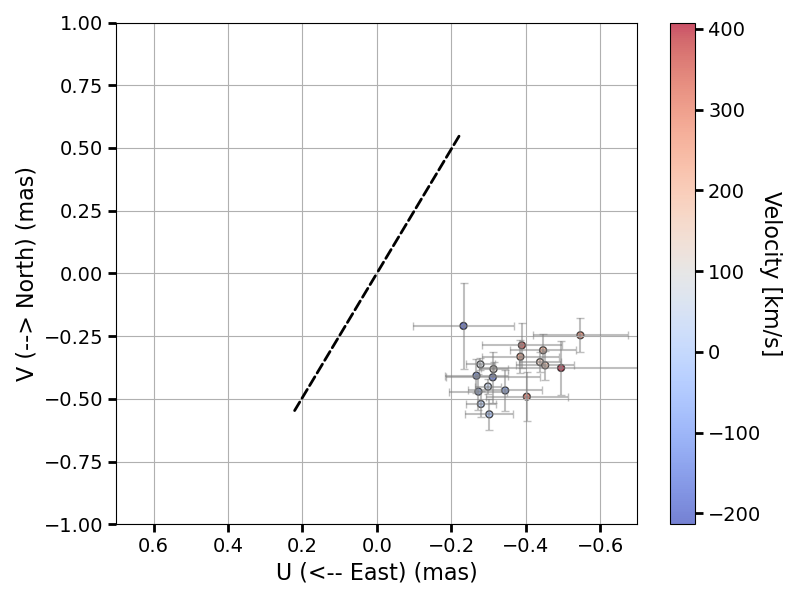}
\includegraphics[width=\columnwidth]{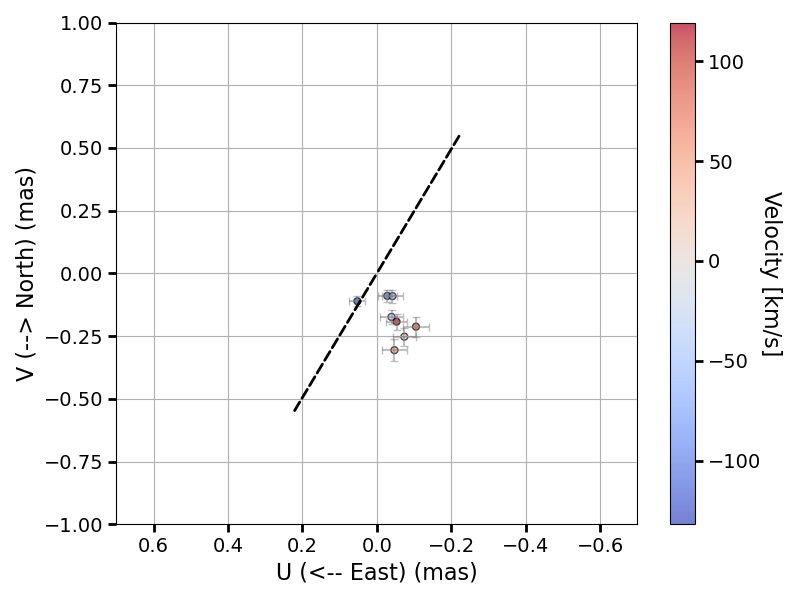} 
\includegraphics[width=\columnwidth]{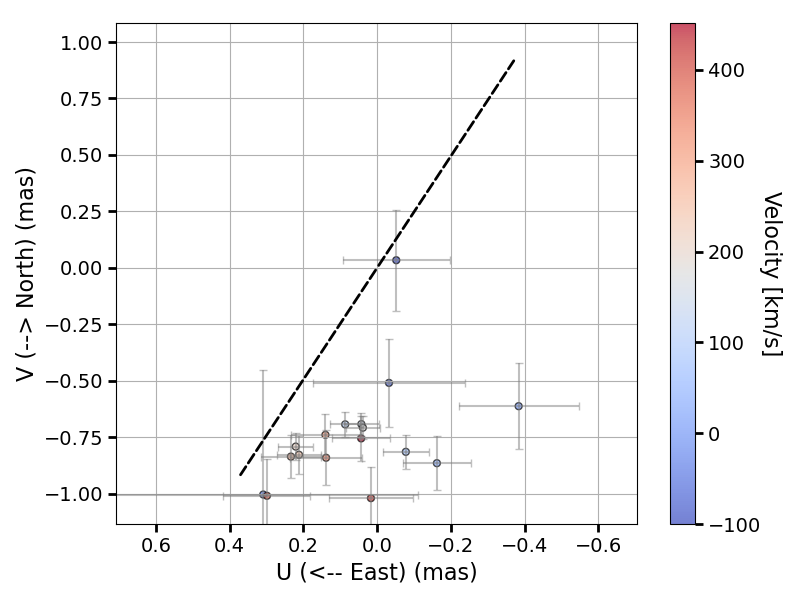}  
\caption{Continuum corrected photocentre displacements across the \brg\ line, the 2.206 $\mu$m \NaI\ doublet, and the first CO overtone bandhead. The colour scale indicates the radial velocity across each spectral feature. The black dashed line corresponds to the PA of the continuum emission.}
\label{fig:shifts}
\end{figure}

The displacement plot of the \brg\, the \NaI\ and the CO emitting regions can be seen in Figure \ref{fig:shifts}. 
Most of the emission in both lines seems to originate along the south to south-west direction.The CO seems to align with the position angle of the disc while the other lines are not. The extent in all cases is quite small. There is no emission coming along the north-east direction, indicating asymmetric emitting regions that could be explained by the closure phase signal in all emitting regions, and the results from the  PMOIRED fit in Figure \ref{fig:M8_CO}.

\section{Closure phase of the lines}
The closure phase corrected for the continuum contribution, also known as the closure differential phase, is a measure of the asymmetry in the emitting region. The procedure to calculate this phase is given below. \\ The triple products of the complex visibilities of a closed triangle gives the bispectrum $\tilde{B}_{ijk}=\widetilde{\mathscr{V}_{ij}}\widetilde{\mathscr{V}_{jk}}\widetilde{\mathscr{V}_{ki}}$. The argument of the bispectrum gives the closure phase of the emitting region \citep{Monnier2007}. In order to calculate the bispectrum, we first need to calculate the complex visibility for each doublet of the triangle. The complex visibility is defined as
\begin{equation}
\widetilde{\mathscr{V}}= V_{line}\cdot e^{i \Delta \phi}
\end{equation}
where $V_{line}$ is the continuum corrected visibility, also known as the pure line visibility, and $\Delta \Phi$ is the differential phase in the Fourier plane (the difference between the Fourier phase of the line and the continuum component, in other words, the continuum corrected phase). 
The continuum-corrected visibilities and the differential phases are calculated according to equations \ref{eq:vline} and \ref{eq:phi} \citep{Weigelt2007}. 

Lastly, taking the argument of the bispectrum will give us the closure differential phase. Calculating the closure differential phase for the 1st CO band head for the four triangles ranges from -50 to -125 degrees (for the four triplets), indicating a strong asymmetry in the CO-emitting region even larger than the one of the continuum.

\section*{Data Availability}

The reduced GRAVITY and PIONIER interferometric observations, as well as the IGRINS spectra used in this article, will be uploaded to the Strasbourg astronomical Data Centre (CDS) and made publicly available upon publication. The raw  interferometric observations are available from the ESO Science Archive under the programme IDs listed in this paper.

\bsp	
\label{lastpage}
\end{document}